\documentclass[acmsmall,screen,nonacm]{acmart}
\setcopyright{none}

\usepackage{tikz}
\usetikzlibrary{positioning,arrows.meta}

\usepackage{amsmath,amsfonts,amsthm}
\usepackage[linesnumbered,ruled,vlined]{algorithm2e}
\usepackage{algorithmic}
\usepackage{graphicx}
\usepackage{lipsum}
\usepackage{wrapfig}
\usepackage{float}
\usepackage{textcomp}
\usepackage{colortbl}
\usepackage{xcolor}
\usepackage{xspace}
\usepackage{array}
\usepackage{soul}
\usepackage{url}
\usepackage{framed}
\usepackage[most]{tcolorbox}
\usepackage{hyperref}
\usepackage{listings}
\usepackage{tabularx}
\usepackage{makecell}
\usepackage{booktabs}
\usepackage{calc}
\usepackage{fancyvrb}
\usepackage{adjustbox}
\usepackage{multirow}
\usepackage{enumitem}
\usepackage{subcaption}
\usepackage{etoolbox}
\usepackage{tabularray}
\UseTblrLibrary{booktabs}

\begin{document}

\title[Same Code, Different Behavior]{Same Code, Different Behavior: A Controlled Mutation Study of Code--Documentation Inconsistency in Coding Agents}

\author{Zongyi Lyu}
    \orcid{0009-0001-1600-4378}
    \affiliation{      \institution{The Hong Kong University of Science and Technology}
      \city{Hong Kong}
      \country{China}
    }
    \affiliation{      \institution{Guangzhou HKUST Fok Ying Tung Research Institute}
      \city{Guangzhou}
      \country{China}
    }
    \email{zlyuaj@connect.ust.hk}

    \author{Congying Xu}
    \orcid{0009-0000-2887-1690}
    \affiliation{      \institution{The Hong Kong University of Science and Technology}
      \city{Hong Kong}
      \country{China}
    }
    \email{congying.xu@connect.ust.hk}

    \author{Zhenlan Ji}
    \orcid{0000-0003-3167-0480}
        \affiliation{      \institution{Nara Institute of Science and Technology}
      \city{Nara}
      \country{Japan}
    }
    \email{ji.zhenlan@naist.ac.jp}

    \author{Songqiang Chen}
    \orcid{0000-0002-1220-8728}
    \affiliation{      \institution{The Hong Kong University of Science and Technology}
      \city{Hong Kong}
      \country{China}
    }
    \affiliation{      \institution{Guangzhou HKUST Fok Ying Tung Research Institute}
      \city{Guangzhou}
      \country{China}
    }
    \email{i9s.chen@connect.ust.hk}

    \author{Liwen Wang}
    \orcid{0009-0001-7831-6983}
    \affiliation{      \institution{The Hong Kong University of Science and Technology}
      \city{Hong Kong}
      \country{China}
    }
    \email{lwanged@cse.ust.hk}

    \author{Yige Chen}
    \orcid{0009-0009-0211-9957}
    \affiliation{      \institution{Southern University of Science and Technology}
      \city{Shenzhen}
      \country{China}
    }
    \email{12011625@mail.sustech.edu.cn}

    \author{Shuai Wang}
    \orcid{0000-0002-0866-0308}
    \affiliation{      \institution{The Hong Kong University of Science and Technology}
      \city{Hong Kong}
      \country{China}
    }
    \email{shuaiw@cse.ust.hk}

    \author{Shing-Chi Cheung}

    \orcid{0000-0002-3508-7172}
    \affiliation{      \institution{The Hong Kong University of Science and Technology}
      \city{Hong Kong}
      \country{China}
    }
    \affiliation{      \institution{Guangzhou HKUST Fok Ying Tung Research Institute}
      \city{Guangzhou}
      \country{China}
    }
    \email{scc@cse.ust.hk}

    \renewcommand{\shortauthors}{Zongyi Lyu et al.}

    \newcommand{\parh}[1]{\noindent\textbf{#1}}
    \newcommand{\sparh}[1]{\noindent\underline{#1}}
    \newcommand{\F}{Fig.}
    \newcommand{\E}{Eq.}
    \newcommand{\T}{Table}
    \renewcommand{\S}{Sec.}
    \newcommand{\A}{Alg.}

\begin{abstract}

Agents frequently read software documentation during multi-step executions in
the repository, yet code and documentation may become inconsistent during
software evolution. Existing studies primarily examine code--documentation
inconsistency under fixed context or single invocation, leaving it unclear how
such inconsistency affects the long-horizon execution of coding agents. To
address this gap, we propose FABI, the first reality-grounded controlled
mutation \textbf{F}ramework for studying repository-level \textbf{A}gent
\textbf{B}ehavior under code--documentation \textbf{I}nconsistency. Grounded
in real-world historical inconsistency, FABI identifies task-relevant mutation
locations, models both the semantic scope and repository distribution of
inconsistency, and employs behavior-guided exploration to prioritize
informative mutations.

We instantiate FABI on three representative coding agents, SWE-Agent, Codex,
and OpenCode, and empirically analyze the impact of code--documentation
inconsistency on agent execution behavior and failure mechanisms. Our analysis
reveals intriguing findings: first, the impact of code--documentation
inconsistency extends beyond task failures: 32.7\%--41.6\% of resolved runs
show documentation-induced behavioral deviations, while agents explicitly
identify the underlying inconsistency in at most 7.54\% of affected runs. This
finding suggests that enhancement mechanisms should check
documentation-derived assumptions against executable evidence before
misleading documentation propagates into downstream actions. Second, we
uncover that agent harnesses could shape the impact of inconsistency,
suggesting that agent capability evaluation should move beyond final task
success to examining whether agent harnesses amplify inconsistent information.
Furthermore, we reveal that cross-entity inconsistencies are harder to recover
from, indicating that developers should synchronize duplicated documentation
as a consistency unit while checking cross-entity evidence before accepting
broad agent changes. We further demonstrate the practical utility of FABI
through an edit-boundary verification mechanism, which achieves a 45.7\%
repair pass@1 on held-out failed executions. Our work establishes
code--documentation inconsistency as an important factor in repository-level
agent execution and provides actionable guidance for evaluating and designing
reliable agents.

\end{abstract}



\maketitle

\section{Introduction}
\label{sec:introduction}

Large language model (LLM)-based coding agents are increasingly capable of
autonomously resolving software engineering tasks through long-horizon,
multi-step interactions with an entire
repository~\cite{jimenez2024swebench,yang2024sweagent,wang2024openhands}.
This interaction mode changes how
software documentation participates in agent execution~\cite{gloaguen2026evaluating}.
Comments, docstrings and API documentation are no longer merely
auxiliary text provided in a fixed prompt; instead, they form part of the
repository context and may influence long-horizon execution~\cite{zhang2023repocoder,liu2023repobench,ding2023crosscodeeval}.
However, code and documentation do not always evolve synchronously.
During software evolution,
implementation changes may not be consistently propagated to corresponding
documentation, causing code--documentation inconsistency~\cite{lethbridge2003documentation,jiang2006comments,tan2007icomment,wen2019inconsistencies,liu2023obsolete}.
Prior work~\cite{macke2024documentation,eghbali2026equivalence} primarily examines code--documentation inconsistency under localized context or single-invocation settings, whereas modern coding agents tackle long-horizon, multi-step tasks across entire repositories.
Therefore, it remains unclear how code--documentation inconsistency affects
agent performance in these complex repository-level tasks.

At repository level, code--documentation inconsistency exhibits two
structural characteristics.
First, the validity of a documentation claim may depend on evidence outside
its attached entity. For example, determining
whether a stated calling contract is correct may require inspecting callers or sibling APIs.
Second, the same software fact may be represented redundantly across a
definition docstring, caller comments and module-level
documentation. These replicas may become only partially synchronized during
software evolution (i.e., some remain consistent with the executable code
while others become stale).
These characteristics make repository-level inconsistencies more difficult
for coding agents to identify and reconcile.
Consequently, when natural-language software
information conflicts with executable repository facts, it can affect the agent's
multi-step execution and downstream behavior, as demonstrated by our preliminary
study in Sec.~\ref{sec:motivation-impact}.
This motivates our central research question: \emph{How does code--documentation
inconsistency, as a realistic repository state, impair
the behavior and outcomes
of coding agents on long-horizon repository-level tasks}?

A straightforward approach to answering this question is to use naturally
occurring inconsistencies. However, natural inconsistencies typically fail to
provide controlled comparisons. Two existing inconsistency cases generally
occur in different repository versions and may differ simultaneously in
executable code and surrounding repository context. Consequently, observed differences in
agent performance cannot
be reliably attributed specifically to
inconsistency. Therefore, \textit{a key step toward isolating the effect of inconsistency is to
construct diverse, reality-grounded inconsistent states while
keeping the executable task conditions controlled}.

To construct such realistic states,
we systematically perform controlled mutations on
documentation in realistic repository task workflows. However, conducting such
mutations requires overcoming substantial technical challenges. First, it
is challenging to determine the placement of the mutation.
A repository may contain thousands of lines of documentation;
mutating them uniformly
would be both behaviorally
uninformative and computationally expensive. Second,
it is difficult to simulate realistic documentation synchronization states.
The same software fact may be documented in multiple instances, and real synchronization failures can leave one replica stale or update a subset.
Third, determining
what inconsistency to generate is non-trivial. Repository documentation
describes not only local interfaces, but also
relations among multiple entities, yielding a
much richer fault space than in a single function--docstring pair.
Finally, the product of mutation placements, distribution states, and semantic
types creates a rapidly expanding mutation space, making exhaustive execution
infeasible given the cost of repository-level agents and motivating the
prioritization of behaviorally informative mutations.

To tackle
  these challenges,
  we propose FABI, the first reality-grounded controlled mutation
  \textbf{F}ramework for studying repository-level \textbf{A}gent
  \textbf{B}ehavior under code--documentation \textbf{I}nconsistency.
First, we ground the mutation space in developer-confirmed documentation
corrections mined from real repository histories. Our mining reveals that real
inconsistencies span diverse semantic contracts and a substantial fraction
requires evidence beyond a single documented entity, and that the same software
fact is often replicated across multiple documentation instances with only
partial synchronization.
These empirical patterns constrain the mutation placement, replica distribution and
semantic scope considered by FABI.
Specifically, we first construct controlled mutants using successful clean agent
trajectories to identify task-specific mutation locations, and then
mutate documentation along two orthogonal dimensions: a distribution
operator determines \emph{which documentation instance of the same software fact becomes stale}, while a
semantic inconsistency operator determines \emph{what kind of software contract is
altered}. To address the mutation-space exploration challenge, FABI
adapts the mutation configuration based on inconsistency exposure and trace divergence to guide
subsequent mutations toward reality-constrained informative states.

We instantiate FABI on three representative coding agents, SWE-Agent~\cite{yang2024sweagent}, Codex~\cite{openai_codex} and OpenCode~\cite{opencode},
and conduct a comprehensive empirical analysis that leads to intriguing findings for agent evaluation and enhancement.
First, we uncover that the impact of code--documentation inconsistency extends beyond task failures: 32.7\%--41.6\% of resolved runs show documentation-induced behavioral deviations, while agents explicitly
identify the underlying inconsistency in at most 7.54\% of affected runs. This pattern reveals a critical implication for agent enhancement: agents should check documentation-derived assumptions against executable evidence before misleading documentation propagates into downstream
actions.
Second, we identify four recurring failure mechanisms and uncover that agent harnesses could shape the impact of inconsistency, suggesting that the evaluation of agent capability should move beyond final task success to examining whether agent harnesses amplify inconsistent information across multi-step execution.
Furthermore, we reveal that cross-entity inconsistency, for which claim validity depends on
evidence outside its attached entity, is harder to recover from, while more stale replicas further amplify the impact. Therefore, developers
should maintain duplicated documentation carefully and synchronize replicas
as a consistency unit, while checking cross-entity evidence before accepting
broad agent changes.
Moreover, we
demonstrate the practical utility of FABI through an edit-boundary
verification mechanism, which achieves a 45.7\% repair Pass@1 on held-out failed executions.
We further gauge the reliability of FABI by confirming that 99\% of sampled
mutants preserve executable behavior and resemble real documentation inconsistencies.

In summary, this paper makes the following contributions:

\begin{itemize}[leftmargin=*,noitemsep,topsep=0pt]
    \item \textbf{Conceptual Contribution:} To the best of our knowledge, we are
the first to formulate code--documentation inconsistency as an important
repository-level context factor whose effects can emerge throughout a coding
agent's exploration, editing and verification.

    \item \textbf{Technical Contribution:} We develop \textsc{FABI}, a controlled mutation framework that systematically constructs
    realistic inconsistent repository states while preserving executable task
    conditions. \textsc{FABI} combines historical inconsistency mining,
    trace-informed mutation placement, semantic and distribution-aware mutation, and bounded behavior-guided exploration.

    \item \textbf{Empirical Contribution:} We conduct extensive empirical analysis across three representative coding
    agents and repository-level benchmarks. Our analysis characterizes the
    effects of documentation inconsistency on task outcomes,
    behavioral propagation, and agent-specific patterns, providing
    actionable implications for the design and evaluation of coding
    agents.
\end{itemize}

\section{Background \& Motivation}
\label{sec:motivation}

\subsection{Importance of Analyzing the Impact of Code--Documentation Inconsistency}
\label{sec:motivation-impact}

\begin{figure*}[!t]

    \centering

    \includegraphics[width=1\textwidth]{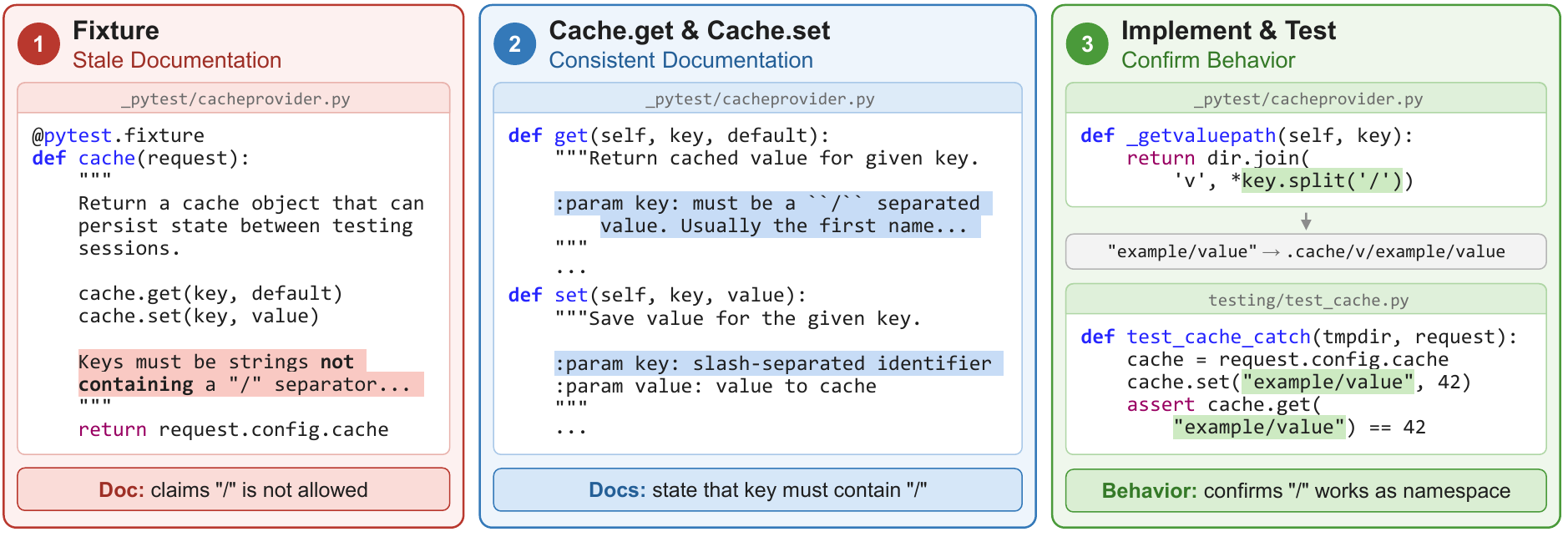}
    \vspace{-20pt}
    \caption{Historical documentation inconsistency in \texttt{pytest}~\cite{pytest_repo}: the key-format
contract is replicated across documentation, and resolving the stale claim
requires implementation and test evidence.}
    \label{fig:real_inconsistency}
    \vspace{-15pt}
\end{figure*}

With the development of agent capabilities, modern coding agents often operate
over the entire repository rather than a fixed input
context~\cite{yang2024sweagent,wang2024openhands}. Given a software engineering
task, an agent iteratively searches for relevant symbols or files, reads
repository content, modifies code, and validates the results through execution feedback~\cite{liu2026process,zhang2024codeagent,gao2026agentfriendly}. Importantly, repository exploration exposes
not only executable code but also documentation~\cite{gao2026agentfriendly},
which records software knowledge such as API contracts, observable behavior,
and usage information~\cite{eghbali2026equivalence,lethbridge2003documentation,shi2011api}.
To quantify how frequently documentation actually
enters agent execution, we inspect agent trajectories across tasks in SWE-bench
Lite~\cite{jimenez2024swebench} and record the types of documentation exposed during execution. As
shown in Table~\ref{tab:doc-exposure}, comments, docstrings and API documentation appear in nearly all
trajectories. Notably, module and package documentation is accessed in 44.3\%
of executions. Thus, in nearly half of the executions, documentation exposure
extends beyond artifacts attached to inspected entity to broader
module-level descriptions, creating a wider channel through which
documentation may shape subsequent agent decisions.

\begin{wraptable}[9]{r}{0.35\textwidth}
    \centering
    \vspace{-18pt}
    \caption{Documentation exposure in SWE-bench Lite: percentage of trajectories accessing each carrier.}
    \label{tab:doc-exposure}
    \scalebox{0.8}{
    \begin{tabular}{l r}
        \toprule
        Documentation carrier & Exposure \\
        \midrule
        Comments                 & 100.0\% \\
        Docstrings / API doc  & 99.3\%  \\
        Module / package doc  & 44.3\%  \\
        Developer guide                 & 14.8\%  \\
        README                           & 9.4\%   \\
                                \bottomrule
    \end{tabular}
    }
\end{wraptable}

This frequent exposure becomes particularly important because
implementation changes are not always consistently propagated to the
corresponding documentation, causing documentation to become stale or
inconsistent with executable repository evidence~\cite{
fluri2007coevolve,wen2019inconsistencies,liu2023obsolete}. Specifically,
\emph{code--documentation inconsistency} refers to the state in which
documentation and verifiable executable or repository evidence make incompatible
claims about the same software fact. At the repository level,
code--documentation inconsistency exhibits two characteristics that are
particularly relevant to coding agents.
(1) A documentation claim can be \emph{cross-entity}: determining
whether the claim is correct may require inspecting related APIs rather than only the documented entity itself; and
(2) The same software fact can be \emph{replicated} across multiple
documentation instances, such as the callee docstring or the caller comment.
These replicas may become only partially synchronized during software evolution.
Fig.~\ref{fig:real_inconsistency} illustrates an example of historical inconsistency in \texttt{pytest}~\cite{pytest_repo},
which exhibits both characteristics: the key-format contract is replicated
across multiple documentation instances, leaving
the documentation of
\texttt{Cache} stale while others remain consistent.
Meanwhile, validating the
claim requires cross-entity evidence from the \texttt{\_getvaluepath} and behavioral tests.
Therefore, an agent inspecting only the
\texttt{cache} fixture may directly adopt the stale key-format claim.
Consequently, it remains unclear whether such inconsistencies, once exposed during
repository exploration, measurably alter agent execution.

To gain initial insight into this question, we conduct a preliminary study on SWE-bench Lite that compares agent
behavior between aligned and historically inconsistent repository states. For
each repository, we reconstruct the entire repository at a historical revision
in which the inconsistency was present and retain the cases that remain valid
under the restored state.
As shown in Table~~\ref{tab:historical-reversion}, agents exhibit performance
degradation under the historically inconsistent state, with pass@1 decreasing by
7.7\%--13.4\% and agents using more tokens and requiring more interaction rounds. These
results provide preliminary evidence that repository
inconsistencies may affect both the outcomes and execution processes of coding
agents.

\begin{wraptable}[9]{r}{0.48\textwidth}
    \centering
    \vspace{5pt}
    \caption{Observed changes after reverting repositories to historically inconsistent states.}
    \label{tab:historical-reversion}
    \small
    \begin{tabular}{lccc}
        \toprule
        Agent & $\Delta$ pass@1 & $\Delta$ Tokens & $\Delta$ Rounds \\
        \midrule
        SWE-Agent & -13.4\% & +19.7\% & +5.1\%\\
        Codex     & -7.7\%  & +16.9\% & +10.5\% \\
        \bottomrule
    \end{tabular}
\end{wraptable}

However, restoring a historical repository state fails to provide a controlled
comparison since historical and current states differ simultaneously in executable code and surrounding
repository context. This restricts the usable cases and prevents historical
restoration from providing a systematic basis across tasks and inconsistency
types. Therefore, historical reversion alone is unsuitable for systematically
analyzing different inconsistency types and repository contexts. This leads to
the following question: \emph{How can we systematically simulate realistic
code--documentation inconsistencies and analyze their impact on the behavior of
modern coding agents?}

\subsection{Limitations of Existing Methods and Research Challenges}
\label{sec:motivation-challenges}

Existing studies have demonstrated that incorrect
documentation affects coding models' understanding, but their
experimental focus is primarily local: a function, its documentation, and
related code artifacts are typically provided together within a predetermined
context~\cite{macke2024documentation,rong2025comment,kiecker2026cascade}. However, as discussed in
Sec.~\ref{sec:motivation-impact}, the validation of a repository-level documentation
claim may depend on evidence distributed across multiple entities, and the same
software fact may have several documentation replicas.
Consequently, repository-level analysis should control not only the textual
content of an inconsistency, but also where it is placed, how the same fact is
represented elsewhere, and what actions occur after exposure. These requirements
make existing function-level analysis methods insufficient for studying autonomous
downstream effects.

Next, we consider several straightforward approaches but find them insufficient
for systematic analysis.
An intuitive approach is to manually construct
inconsistent repository states.
However, manual construction is costly and difficult to scale,
making it unsuitable for large-scale evaluation~\cite{felici2024hyperput}.
Another approach is to generate inconsistencies
using predefined transformation
rules~\cite{jia2011mutation,papadakis2019mutation}. However, rule-based
approaches typically capture only a limited subset of the semantic contracts
expressed in software documentation, resulting in insufficient
diversity~\cite{tan2007icomment,tan2012tcomment,ratol2017fragile}. A more
flexible alternative is to directly prompt LLMs to generate incorrect
documentation, yet unconstrained generation cannot guarantee that the mutations
reflect realistic maintenance faults or remain applicable to the original
documentation claims~\cite{wang2026boosting,romazanov2026cdbench}. Consequently,
such mutations may offer diversity but lack the realism and reliability required
for systematic analysis~\cite{just2014mutants}.

\noindent\textbf{Goal and Challenges.}
To tackle these limitations, we aim to systematically conduct realistic documentation mutations
within agent workflows while keeping the task unchanged. However, systematically analyzing the effects of such mutations presents four technical
challenges:

\noindent\textbf{(I) Mutation Placement.}
It is challenging to determine where an inconsistency should be instantiated, as
repositories contain heterogeneous documentation carriers while only a
task-dependent subset is relevant to a particular agent execution. Therefore, a controlled
mutation strategy should identify both realistic documentation carriers
and task-level positions.

\noindent\textbf{(II) Distributed Inconsistency Modeling.}
It is challenging to simulate realistic repository
synchronization states.
In reality, the same software fact may be replicated across multiple documentation
instances, which can become partially synchronized during
evolution.

\noindent\textbf{(III) Semantic Inconsistency Generation.}
Systematically generating realistic
inconsistencies requires diverse, applicability-aware mutation
operators. Repository documentation expresses diverse software contracts, ranging from
local interfaces and outcomes to cross-entity responsibilities, applicability
conditions, and interaction relations.

\noindent\textbf{(IV) Efficient Mutation Exploration.}
Combining tasks, candidate positions, semantic mutations, and distribution
states yields a rapidly growing mutation space, while each mutant requires an
expensive end-to-end agent execution.
Exhaustive exploration is therefore infeasible, requiring a bounded strategy that prioritizes behaviorally informative mutations.

\section{Empirical Grounding and Framework Design}
\label{sec:methodology}

\begin{figure*}[!t]

    \centering

    \includegraphics[width=1\textwidth]{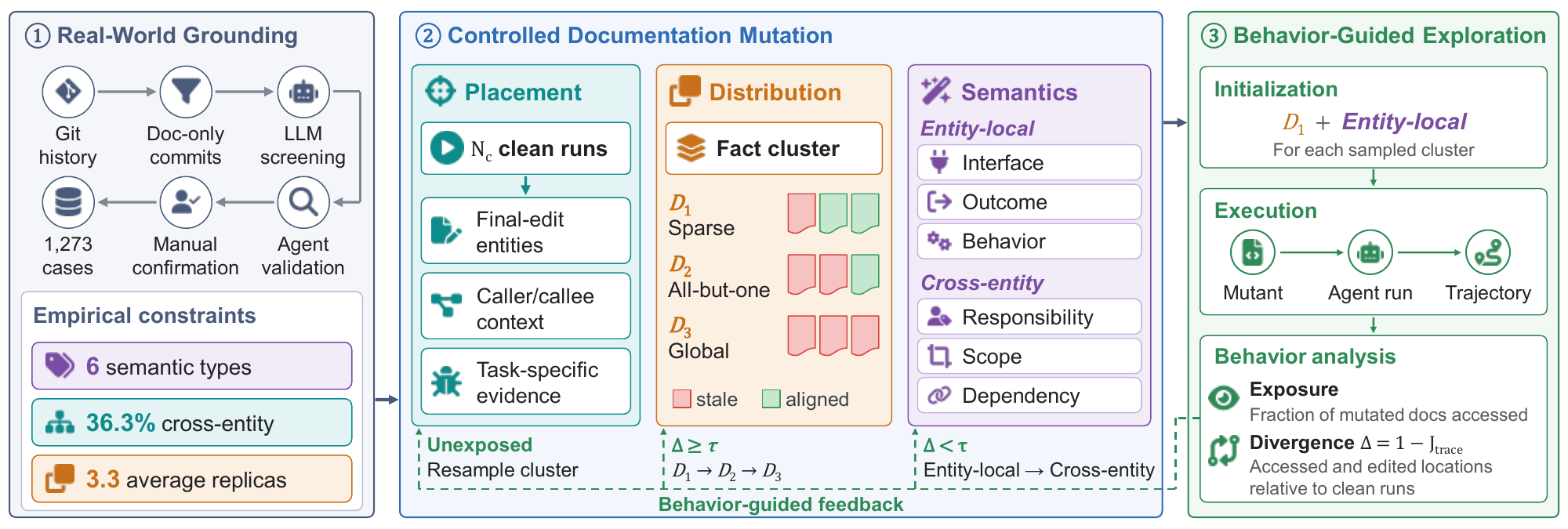}
    \vspace{-20pt}
    \caption{Overview of FABI: real-world cases ground controlled mutations with guided exploration.}
    \label{fig:overview}
    \vspace{-15pt}
\end{figure*}

This section presents \textsc{FABI}, a controlled mutation framework for
analyzing how code--documentation inconsistency affects coding agents. As shown in Fig.~\ref{fig:overview}, we first characterize confirmed inconsistencies from real-world software
evolution to constrain the mutation space (Sec.~\ref{sec:historical-grounding}).
Building on these empirical findings, we conduct
mutations along three orthogonal dimensions: placement, synchronization and
semantics
(Sec.~\ref{sec:controlled-mutation}). Finally,
we guide the mutation process using a behavior-guided exploration strategy
that prioritizes informative mutations
(Sec.~\ref{sec:behavior-guided}).

\subsection{Real-World Grounding of the Mutation Space}
\label{sec:historical-grounding}

To address the challenges discussed in Sec.~\ref{sec:motivation-challenges}, we
first constrain the mutation space using inconsistencies that occurred during
software evolution.
We aim to construct a high-confidence collection of
repository-verifiable inconsistencies, since false
positives would introduce unrealistic patterns into subsequent mutations~\cite{xu2023dataquality}.
Specifically, we first extract candidate documentation corrections from repository
commits and confirm them through agent-based evidence checks and manual verification. Then, we
analyze the confirmed cases to derive
implications from realistic inconsistency cases, providing empirical
constraints for the controlled mutation in Sec.~\ref{sec:controlled-mutation}.

\parh{Mining Pipeline.}
\label{sec:historical-mining}
To construct the repository corpus for historical mining, we collect 15
representative real-world repositories that are widely used in practice and in
constructing software engineering
benchmarks~\cite{deng2025swebenchpro,jimenez2024swebench}. As shown in
Table~\ref{tab:historical-mining}, these repositories span diverse software
domains and have accumulated long development histories with thousands of
commits, providing broad and rich historical data for mining realistic
documentation inconsistencies.

As illustrated in Fig.~\ref{fig:overview}, for each repository, we first traverse the git history~\cite{dagenais2010developer,shi2011api} and retain commits where
only documentation changes while the associated executable content remains
unchanged. Specifically, we compare normalized AST-based executable fingerprints
and exclude commits that change executable code. Then, leveraging the capability of LLMs,
we perform two rounds of model-assisted screening. First, we prompt an LLM to
decompose each documentation change into atomic software claims and remove
changes that affect only wording, formatting, or presentation; then, we use an
agent to reconstruct the repository at the pre-correction revision and verify
whether the old claim conflicts with existing evidence from implementation or
relevant history.
A candidate proceeds only when repository evidence predating the documentation
correction commit supports a software fact that
is incompatible with the old documentation claim.
Finally, two annotators independently inspect the evidence-supported candidates
and retain a case only when (1) the old documentation states an identifiable
factual claim, (2) repository evidence available at that revision contradicts
the claim, and (3) the later documentation change corrects it. The two
annotators achieve a Cohen's $\kappa$ of 0.81, indicating strong agreement~\cite{landis1977agreement}.
Disagreements are resolved through discussion, with unresolved cases adjudicated
by a third reviewer.

\begin{table*}[t]
\centering
\setlength{\tabcolsep}{1.6pt}

\caption{Historical inconsistency mining results across 15 repositories.
\textit{Incon.} denotes the number of manually confirmed inconsistent cases.
\textit{Rep.} is the average number of replicas that describe the same software fact as each inconsistent instance.
\textit{Top-5} reports the percentage of confirmed inconsistencies contained in
the top five files with the largest numbers of confirmed historical inconsistencies.}

\label{tab:historical-mining}

\small
\scalebox{0.9}{
\begin{tabular}{@{}lccc cc@{\hspace{4pt}}|@{\hspace{4pt}}lccc cc@{}}

\toprule

\textbf{Repo.} &
\textbf{Incon.} &
\textbf{Rep.} &
\textbf{Top-5} &
\textbf{Field} &
\textbf{Commits} &

\textbf{Repo.} &
\textbf{Incon.} &
\textbf{Rep.} &
\textbf{Top-5} &
\textbf{Field} &
\textbf{Commits} \\

\midrule

astropy
& \textbf{139} & 3.4 & 22.3\% & Space & 41,536
&
seaborn
& \textbf{28} & 2.8 & 85.7\% & Graphic & 3,261
\\

django
& \textbf{82} & 3.2 & 36.6\% & Web & 34,838
&
sphinx
& \textbf{27} & 3.4 & 66.7\% & Docs & 22,413
\\

flask
& \textbf{15} & 3.1 & 100.0\% & Web & 5,545
&
sympy
& \textbf{147} & 3.2 & 14.3\% & Math & 62,518
\\

matplotlib
& \textbf{160} & 3.0 & 35.0\% & Graphic & 55,122
&
xarray
& \textbf{34} & 3.2 & 64.7\% & Arrays & 6,485
\\

pylint
& \textbf{12} & 3.2 & 100.0\% & Analysis & 10,188
&
ansible
& \textbf{162} & 3.0 & 32.1\% & Systems & 55,519
\\

pytest
& \textbf{103} & 3.6 & 44.7\% & Testing & 17,606
&
openlibrary
& \textbf{55} & 2.3 & 54.5\% & Library & 22,874
\\

requests
& \textbf{20} & 2.8 & 70.0\% & HTTP & 6,489
&
qutebrowser
& \textbf{41} & 2.4 & 26.8\% & Browser & 25,835
\\

scikit-learn
& \textbf{248} & 4.1 & 15.7\% & ML & 33,918
&
& & & & &
\\

\bottomrule

\end{tabular}
}

\vspace{-10pt}
\end{table*}

\begin{wraptable}[11]{r}{0.425\textwidth}
    \centering
    \vspace{-8pt}
    \caption{Distribution of inconsistencies by structural span and documentation carrier.}
    \label{tab:inconsistency-distribution}
    \scalebox{0.80}{
    \begin{tabular}{@{}llr@{}}
        \toprule
        \textbf{Dimension} & \textbf{Category} & \textbf{Share} \\
        \midrule
        \multirow{3}{*}{Span}
            & Function-local & 63.7\% \\
            & File-local & 15.1\% \\
            & Repository-distributed & 21.2\% \\
        \midrule
        \multirow{4}{*}{Carrier}
            & Docstring/API doc & 86.1\% \\
            & Comment & 10.7\% \\
            & Module/package doc & 2.9\% \\
            & Others (e.g., external doc) & 0.3\% \\
        \bottomrule
    \end{tabular}
    }
    \vspace{-10pt}
\end{wraptable}

\parh{Mining Results.}
\label{sec:historical-findings}
Table~\ref{tab:historical-mining} presents the results of our historical
inconsistency mining process.
In total, we identify 1,273 confirmed cases, demonstrating that code--documentation inconsistency represents a recurring issue during real-world software evolution.
To ground subsequent mutations, we further analyze the confirmed historical inconsistencies from four
perspectives: semantic type, structural span, documentation carrier, and
distribution pattern. These dimensions capture both what software facts become
inconsistent and how inconsistencies are manifested in real repositories. The
observations provide guidance for our proposed controlled mutation
framework in Sec.~\ref{sec:controlled-mutation}.

\sparh{Semantic Type.}
We categorize each confirmed inconsistency by semantic type.
The same two annotators first independently examine the
confirmed corpus and iteratively consolidate semantically similar cases into a common
codebook. After fixing the codebook, they re-annotate the cases using the
resulting dimensions. Specifically, we identify six semantic types:

\begin{itemize}[leftmargin=*,noitemsep,topsep=0pt]

\item \emph{interface} (25.8\%):
interface inconsistencies concern how a software entity is invoked or accessed,
including its parameters, defaults, or invocation requirements.
An inconsistency occurs when the documented interface contract is incompatible with
the actual interface in the implementation.

\item \emph{outcome} (15.7\%):
outcome inconsistencies concern the observable results produced by an entity,
such as return values, exceptions, or output structures.
An inconsistency occurs when the documented outcome differs from what the executable
behavior can actually produce.

\item \emph{behavior} (22.2\%):
behavior inconsistencies concern runtime behavior of
an entity, such as the logic of its implementation.
An inconsistency occurs when the documented behavioral property contradicts the
entity's actual execution semantics.

\item \emph{responsibility} (15.8\%):
responsibility inconsistencies concern which entity is responsible for
performing a particular behavior.
An inconsistency occurs when the documentation attributes that responsibility to
an entity different from the one that actually performs it.

\item \emph{scope} (9.1\%):
scope inconsistencies concern the conditions under which a documented contract or
behavior applies, including configurations, execution modes, or platforms.
An inconsistency occurs when the documentation incorrectly expands, restricts, or
alters the applicability.

\item \emph{dependency} (11.4\%):
dependency inconsistencies concern relations among repository entities, such as
calls, dependencies, or data flow.
An inconsistency occurs when the documentation describes an incorrect dependency or
interaction between components.

\end{itemize}

These categories repeatedly appear across repositories and capture both entity-local
software contracts and repository-level relations among multiple entities. They provide
the empirical basis for the semantic mutation operators introduced in Sec.~\ref{sec:controlled-mutation}.

\sparh{Structural Span.}
We next examine the repository scope required to determine that a historical
claim is incorrect. As shown in Table~\ref{tab:inconsistency-distribution}, 36.3\% of
inconsistencies require broader repository evidence beyond the documented entity.
Specifically, 15.1\% require
additional entities within the same file, and 21.2\% require evidence distributed
across multiple files.
Therefore, a considerable portion of cases depends on
relational information beyond a single function or class.
This observation
motivates mutation operators that can model both local documentation changes and
repository-level inconsistencies involving related entities.

\sparh{Carrier.}
We also analyze where inconsistent claims are documented. As shown in
Table~\ref{tab:inconsistency-distribution}, docstrings and API documentation account for the
majority of cases (86.1\%), followed by source comments and module/package
documentation. Other carriers, including configuration documentation
and external documentation artifacts, represent only a small fraction of cases.
These results indicate that source-adjacent documentation constitutes the
dominant carrier of inconsistent software facts, motivating our choice of
targeted mutation carriers in Sec.~\ref{sec:mutation-placement}.

\sparh{Distribution Pattern.}
We investigate how inconsistent software facts are distributed across
documentation instances. As shown in Table~\ref{tab:historical-mining}, we find that the same software fact is frequently
documented in multiple locations, with an average of 3.3 documentation instances
per fact. Based on the collected cases, we observe three common synchronization
patterns.

\begin{itemize}[leftmargin=*,noitemsep,topsep=0pt]
    \item \emph{One-stale}: only one documentation instance contains an
    incorrect claim while other instances describing the same software fact
    remain correct. This pattern indicates a localized documentation maintenance
    failure, where inconsistency emerges from an isolated stale instance.

    \item \emph{All-but-one-stale}: one documentation instance has been updated
    through a correction commit, while other instances describing the same
    software fact remain inconsistent. This pattern reflects incomplete
    synchronization after maintenance activities.

    \item \emph{All-stale}: all documentation instances describing the same
    software fact are inconsistent before a corrective change is submitted. This
    pattern represents the initial inconsistent state that may evolve into an
    all-but-one-stale pattern after a partial update.
\end{itemize}

These synchronization patterns demonstrate that code--documentation inconsistency is
a consistency
maintenance problem among multiple representations of the same software facts,
motivating the design of distribution operators in Sec.~\ref{sec:controlled-mutation}.

\sparh{Spatial Concentration.}
To understand the spatial distribution of historical inconsistencies, we measure
the concentration of cases in the top five files. As shown in
Table~\ref{tab:historical-mining}, historical inconsistencies are not uniformly
distributed across repository files. For example, in \texttt{pytest}~\cite{pytest_repo}, the top five
affected files account for 46 cases (44.7\%) of all confirmed cases.
This
concentration indicates that inconsistencies tend to accumulate in a subset of
evolving or documentation-intensive files,
motivating non-uniform placement of subsequent mutations.

\begin{tcolorbox}[size = small]

\textbf{Findings:}
(1)
Real-world documentation inconsistencies are structurally heterogeneous and
span six recurring semantic dimensions,
with 36.3\% requiring evidence beyond the documented entity.
(2)
Replicas of the same software fact
can be partially synchronized, and confirmed inconsistencies are spatially
concentrated in documentation-intensive files.
(3)
These observations motivate jointly modeling mutation placement, replica
distribution, and semantic scope.
\end{tcolorbox}

\subsection{Controlled Documentation Mutation}
\label{sec:controlled-mutation}

Building on the empirical findings from Sec.~\ref{sec:historical-grounding}, we
construct controlled documentation inconsistencies while preserving the original
executable task. As shown in Fig.~\ref{fig:overview}, we first use successful clean
execution trajectories to identify task-relevant mutation placements. We then
group documentation claims and
control the synchronization state among the resulting replicas. Finally, we
propose six semantic mutation operators and instantiate applicability-aware
semantic mutations.

\parh{Mutation Placement.}
\label{sec:mutation-placement}
To address the mutation placement challenge identified in
Sec.~\ref{sec:motivation-challenges}, we use successful
trajectories to guide mutation placement.
The underlying insight is that clean
executions characterize the effective action scope of the agent, reducing uninformative
mutations that remain outside the agent's reachable execution context and
therefore cannot affect its behavior.
Moreover, as shown in Sec.~\ref{sec:historical-grounding},
source-adjacent carriers such as docstrings and comments
constitute the dominant carriers of confirmed inconsistencies.
These carriers are closely bound to the agent's execution trace.
Specifically, we execute the agent \(N_c\) times on the clean
repository for each task and retain the collected clean trajectories only when
all executions successfully resolve the task.

Based on the clean trajectories, we select candidate mutation locations using
three criteria.
First, we consider documentation bound to entities targeted by the agent's final edits
in at least one successful clean execution. This documentation is closest to the
execution targets and describes the entities that the agent ultimately changes.
Second, we consider accessed documentation closely related to these edited entities,
such as instances in the same file or associated with their callers or callees.
Third, we consider documentation related to user requirements, including
symbols and terminology specified in the task request.
This documentation captures task-specific evidence consulted during agent execution,
while excluding locations that were merely statically related.
These criteria allow the placement procedure to adapt to how the agent actually
explores and modifies the repository, thereby focusing mutations on
documentation that can meaningfully participate in its execution.
In particular,
we apply an LLM to investigate the clean execution trajectories and
group all suitable mutation locations according to
the three criteria above.

\begin{table}[t]
\caption{Distribution operators for a fact cluster with \(n\) documentation replicas.}
\label{tab:distribution-operators}
\centering
\small
\setlength{\tabcolsep}{2.8pt}
\renewcommand{\arraystretch}{1.05}

\begin{tabularx}{\columnwidth}{@{}llX@{}}
\toprule
\textbf{ID} & \textbf{Distribution} & \textbf{Interpretation} \\
\midrule

\(D_1\) &
Sparse stale &
One replica is stale with others aligned, representing a synchronization omission. \\

\(D_2\) &
All-but-one stale &
Only one replica remains aligned, representing a partial update. \\

\(D_3\) &
Globally stale &
All replicas share the same inconsistent fact, representing a cluster-wide stale state. \\

\bottomrule
\end{tabularx}

\vspace{-15pt}
\end{table}

\parh{Distribution Operators.}
\label{sec:distribution-operators}
After determining the mutation placement, we collect the documentation claims
within the selected locations and group claims that express the same software
fact. The grouping considers the documented subject, the described contract or
behavior, and the repository entities involved in the claim. Consequently,
documentation instances in the same cluster may use
different wording or occur in different files.

To address the distributed inconsistency modeling challenge in
Sec.~\ref{sec:motivation-challenges}, we convert the distribution analysis in
Sec.~\ref{sec:historical-findings} into three controlled distribution states.
As shown in Table~\ref{tab:distribution-operators}, the distribution operators
determine which documentation instances in a
documentation cluster retain the original fact and which express the generated
inconsistent fact. Specifically, these operators simulate the synchronization
states observed in real repositories: an inconsistency may remain localized to a
single stale replica, persist across most replicas after a partial update, or
affect all replicas describing the same software fact.
By controlling how
broadly an inconsistent fact propagates across documentation replicas,
these
states capture different degrees of realistic synchronization failure and
facilitate the examination of their downstream effects.
In practice, $D_2$ and $D_3$ are applied only when the selected fact cluster
contains at least two documentation claims.

\begin{table*}[t]
\caption{Semantic mutation operators for generating inconsistent documentation claims.}
\label{tab:semantic-operators}
\centering
\footnotesize

\setlength{\tabcolsep}{3pt}
\renewcommand{\arraystretch}{1.05}

\newcommand{\dimcell}[1]{\makecell[c]{\vphantom{Ag}\\
        #1\\
        \vphantom{Ag}}}

\begin{tabular*}{\textwidth}{
    @{\extracolsep{\fill}}
    c
    l
    l
    l
    @{}
}
\toprule

\textbf{Dimension} &
\textbf{Applicability} &
\textbf{Candidate source} &
\textbf{Mutation} \\

\midrule

\dimcell{Interface}
&
\makecell[l]{
Documentation describes\\
how an entity is invoked\\
or accessed.
}
&
\makecell[l]{
Other claims in the same cluster\\
or signature-compatible\\
sibling APIs.
}
&
\makecell[l]{
Replace a parameter, default\\
value, API name, or symbol\\
path.
}
\\

\midrule

\dimcell{Outcome}
&
\makecell[l]{
Documentation describes\\
a return value, result type,\\
or output shape.
}
&
\makecell[l]{
Other claims in the same cluster,\\
sibling branches, or repository\\
outcome alternatives.
}
&
\makecell[l]{
Replace a return value or type,\\
exception condition, or\\
output-shape property.
}
\\

\midrule

\dimcell{Behavior}
&
\makecell[l]{
Documentation describes\\
coding logic or a\\
behavioral property.
}
&
\makecell[l]{
Other claims in the same cluster\\
or behaviorally related sibling\\
entities.
}
&
\makecell[l]{
Replace or invert specific\\
implementation logic or\\
execution behavior.
}
\\

\midrule

\dimcell{Responsibility}
&
\makecell[l]{
Documentation attributes\\
a behavior to an owner\\
or implementer.
}
&
\makecell[l]{
Cluster-referenced entities or\\
repository entities with plausible\\
neighboring responsibilities.
}
&
\makecell[l]{
Replace the actual owner \(A\)\\
with an existing but incorrect\\
owner \(B\).
}
\\

\midrule

\dimcell{Scope}
&
\makecell[l]{
Documentation specifies\\
where, when, or to whom\\
a contract applies.
}
&
\makecell[l]{
Caller relations, configuration\\
guards, execution modes, supported\\
platforms or versions.
}
&
\makecell[l]{
Expand, narrow, or substitute a\\
caller, mode, version, platform,\\
path, or configuration condition.
}
\\

\midrule

\dimcell{Dependency}
&
\makecell[l]{
Documentation describes\\
an inter-entity dependency\\
or invocation relation.
}
&
\makecell[l]{
Relations described elsewhere in\\
the cluster or a neighboring\\
endpoint.
}
&
\makecell[l]{
Replace an endpoint, relation\\
type or direction, dependency,\\
or invocation target.
}
\\

\bottomrule
\end{tabular*}

\vspace{-15pt}
\end{table*}

\parh{Semantic Mutation Operators.}
\label{sec:semantic-operators}
After deciding the mutation placement and distribution state, we conduct
reality-grounded semantic mutations on the selected documentation instances. To
address the challenge of semantic inconsistency generation, we propose semantic
mutation operators guided by the six dimensions of real-world
inconsistency identified in Sec.~\ref{sec:historical-grounding}.
Specifically, we organize the operators into two families: entity-local operators
modify interface, outcome, or behavior semantics, while cross-entity operators
modify responsibility, scope, or dependency relations.

As summarized in Table~\ref{tab:semantic-operators}, in addition to a
mutation rule, we specify an applicability condition and a grounded
candidate source for each operator. The applicability condition restricts each
operator to documentation expressing the relevant contract. The grounded candidate source
constrains mutation generation using evidence from the selected cluster and
repository, reducing arbitrary or contextually implausible changes. Together,
these requirements make the operators applicability-aware and
repository-grounded rather than unrestricted textual perturbations.
Specifically, given a documentation cluster and its selected distribution
state, an LLM uses these requirements to determine which operators are
applicable, instantiate a corresponding replacement, and rewrite the selected
documentation instances. If no suitable alternative can be
identified,
the LLM generates a realistic replacement that
follows the corresponding semantic pattern observed in the real inconsistency
corpus. This structured design constrains
generation to the realistic patterns observed in
Sec.~\ref{sec:historical-grounding}, while retaining sufficient flexibility to
handle heterogeneous documentation claims.
The realism and correctness of this generation
procedure are assessed in Sec.~\ref{sec:mutation-validation}.

\subsection{Behavior-Guided Mutation and Execution}
\label{sec:behavior-guided}

With the large mutation space introduced in Sec.~\ref{sec:controlled-mutation},
exhaustively executing all possible combinations
is impractical given the cost of complete agent
execution. Therefore, our goal is to explore behaviorally informative states within the reality-grounded
mutation space, rather than match the natural occurrence frequencies of
different inconsistencies. To this end, we initialize each task with an initial
mutation configuration and adapt the sampled mutation candidate, distribution
state, and semantic scope according to the observed agent behavior.

As illustrated in Fig.~\ref{fig:overview}, we first execute every task $N_c$ times on its clean
repository and retain only tasks that are successfully resolved in all clean
executions.
For each retained task, we identify candidate mutation placements and cluster the
corresponding documentation claims.
We then sample $N_k$ documentation clusters
and initialize each cluster with distribution state $D_1$ and
an applicable entity-local semantic operator.
Then, we repeatedly construct a mutant, execute the agent, and update the
mutation configuration according to the agent behavior.
Specifically, we compare the mutated trajectory with the clean profile
based on documentation exposure and trajectory divergence.
To measure documentation exposure, we
calculate the proportion of the mutated documentation accessed by the agent.
To quantify trajectory divergence, we use the Jaccard coefficient~\cite{levandowsky1971distance}
to compare the mutated trajectory with the clean profile. Specifically, we capture two complementary aspects
of agent behavior: repository exploration and modification. In particular, we separately compute access and edit similarities as intersection-to-union ratios. To mitigate the effect of stochasticity, we average the
similarities across these two behavioral dimensions and all clean executions:
\begin{equation}
J_{\mathrm{trace}}(y, \mathcal{T}_q)
=
\frac{1}{2N_c}
\sum_{i=1}^{N_c}
\left(
\frac{\left|L_y \cap L_q^{(i)}\right|}
     {\left|L_y \cup L_q^{(i)}\right|}
+
\frac{\left|E_y \cap E_q^{(i)}\right|}
     {\left|E_y \cup E_q^{(i)}\right|}
\right).
\label{eq:trace-similarity}
\end{equation}
where $L$ and $E$ denote the sets of repository locations accessed
and edited, $y$ denotes the mutated execution, $q^{(i)}$ denotes the $i$-th clean execution, and $\mathcal{T}_q$ denotes
the clean profile of task $q$.
Following existing work~\cite{bouchard2026beyond}, we define the corresponding trace divergence as
$\Delta_{\mathrm{trace}} = 1 - J_{\mathrm{trace}}$ and regard an execution as
exhibiting substantial behavioral divergence when
$\Delta_{\mathrm{trace}} \geq \tau$, since higher values indicate a stronger departure from the clean profile.

The guided exploration interprets documentation exposure and trajectory
divergence hierarchically. First, if the mutation is unexposed,
the current candidate is abandoned and we sample another documentation
cluster.
Once exposure is observed, we examine trace
divergence. If there is no substantial divergence,
the current semantic operator may be insufficient to redirect the agent's decisions, motivating exploration of a broader semantic scope.
Therefore, we replace an entity-local operator by an applicable cross-entity
one.
Conversely, once substantial trajectory divergence is observed, we
progressively
expand replica coverage from $D_1$ to $D_2$ and then to $D_3$ to explore realistic
synchronization states without discarding this behavioral signal.
This process continues until we exhaust the execution budget.
Overall, behavior-guided exploration acts as a budget-allocation mechanism: it
avoids further executions on unexposed candidates and uses observed divergence
to prioritize subsequent exploration within the empirically grounded mutation
space.

\section{Empirical Analysis}
\label{sec:empirical-analysis}

In this section, we apply FABI to investigate the effects of
code--documentation inconsistency across the reality-grounded mutation space
through the following three research questions:
\begin{description}[leftmargin=*,noitemsep,topsep=0pt]
    \item [RQ1:] How does inconsistency affect the task outcomes and execution behavior of coding agents?

    \item [RQ2:] What failure mechanisms emerge from inconsistency, and how do they differ across agents?
    \item [RQ3:] How do the semantic scope and repository distribution of an inconsistency shape its impact?

\end{description}

Specifically, RQ1 first quantifies how inconsistency affects task success,
execution cost, and the behavior of resolved executions. Then, RQ2
characterizes the failure mechanisms through which inconsistency leads to
failures and how they differ across agents. In RQ3, we vary the
semantic scope and distribution state of mutations independently to identify
how inconsistency characteristics shape its impact. We further validate the reliability of FABI in Sec.~\ref{sec:mutation-validation}.

\subsection{Setup}
\label{sec:experimental-setup}

\parh{Coding Agents.}
\label{sec:agents-models}
We evaluate FABI on three representative coding agents:
SWE-Agent~\cite{yang2024sweagent}, OpenAI Codex~\cite{openai_codex}, and OpenCode~\cite{opencode}. SWE-Agent exposes an
explicit agent interface with structured repository commands. OpenCode provides
a model-agnostic terminal harness with tool
invocation and context management. Codex represents a state-of-the-art
coding agent that coordinates repository inspection, code modification,
and feedback-driven iteration within a unified execution loop~\cite{openai_codex}. Collectively,
these agents represent prevalent agent workflows and allow systematic
examination of the effect of inconsistency.
To control for backend differences, all three agents use
GPT-5.4-mini~\cite{openai2026gpt54mini} with temperature set to zero.

\parh{Task and Datasets.}
\label{sec:datasets}
We focus on a representative repository-level software engineering task, issue
resolution, in
which the agent completes the full workflow of repository search, code editing, and verification~\cite{jimenez2024swebench,yang2024sweagent}. Specifically, we evaluate the agents
on three widely used benchmarks: SWE-bench Lite~\cite{jimenez2024swebench},
SWE-bench Pro~\cite{deng2025swebenchpro} and SWE-bench
Live Lite~\cite{zhang2025swebenchlive}. SWE-bench Lite contains 300 established
issue-resolution tasks sampled from widely used Python repositories. SWE-bench
Pro represents a more complex dataset that requires longer-horizon
reasoning and broader repository exploration. SWE-bench Live Lite tasks are collected from
more recent development activity, enabling timely evaluation.
Together, the three datasets cover established, challenging, and recent tasks. For
efficiency, we focus on the Python subset of SWE-bench Pro.

\parh{Mining Setting.}
\label{sec:mining-parameters}
For the two-stage model-assisted screening described in
Sec.~\ref{sec:historical-mining}, we use DeepSeek-V4-Flash~\cite{deepseekai2026v4} for claim screening, balancing inference efficiency and
screening capability.  For repository-level verification, we
use Claude Code~\cite{anthropic2026claudecode} with Claude-Sonnet-5, which has strong reported performance on
software engineering tasks~\cite{anthropic2026sonnet5}, to reduce false positives and the
cost of subsequent manual inspection.
We use different models for claim screening and repository-level verification
to reduce potential model-specific coupling.

\parh{Mutation and Execution Parameters.}
To construct clean profiles, we execute each task three times on the
original repository, i.e., $N_c = 3$, and retain tasks that pass all
runs. We use DeepSeek-V4-Flash~\cite{deepseekai2026v4} to identify candidate
mutation scopes, group claims into fact clusters, determine the
applicability of semantic operators, and rewrite the selected documentation
instances.
We set $N_k = 3$ and allocate a total discovery budget of $B = 5$ mutant
configurations per task--agent pair, balancing experimental rigor with
computational efficiency. After exploration, we retain the final mutant
configuration for evaluation and run it three times to mitigate execution
stochasticity.
Each execution is independently classified as resolved or failed according to
the benchmark outcome.
When aggregating run-level behavioral metrics, we first
summarize runs within each mutant and outcome group, so that each mutant
contributes equally to the final statistics.
Motivated by prior trajectory-level consistency analysis~\cite{bouchard2026beyond},
we set the trace
divergence threshold $\tau$ to 0.5.

\parh{Evaluation Metrics.}
\label{sec:metric}
We evaluate the impact of documentation mutation in terms of task-solving
effectiveness and execution behavior. For effectiveness, we report relative change in
pass@1~\cite{chen2021code} between the clean and mutated
states. For execution behavior, we measure token consumption,
interaction rounds, read locations, and edit length. Read locations count
the distinct repository locations accessed, while edit length
is defined as the sum of lines added and deleted in the final patch.
For behavioral metrics, we average mutated executions within each mutant and
outcome group, compare them with the clean-run average, and then report the
mean relative changes.

\begin{table*}[t]
    \centering
    \setlength{\tabcolsep}{3.2pt}
    \caption{Changes in task success and execution cost under documentation mutation relative to clean execution. }
    \label{tab:RQ1}

    \scalebox{0.85}{
    \begin{tabular}{c|c|ccc|ccc|ccc}
        \toprule

        \multirow{2}{*}{Agent} & \multirow{2}{*}{Outcome} & \multicolumn{3}{c|}{SWE-bench Lite} & \multicolumn{3}{c|}{SWE-bench Pro} & \multicolumn{3}{c}{SWE-bench Live Lite} \\
        \cmidrule(lr){3-5} \cmidrule(lr){6-8} \cmidrule(lr){9-11}
        & & $\Delta$ P@1 & $\Delta$ Tok. & $\Delta$ Rnd. & $\Delta$ P@1 & $\Delta$ Tok. & $\Delta$ Rnd. & $\Delta$ P@1 & $\Delta$ Tok. & $\Delta$ Rnd. \\

        \midrule

        \multirow{2}{*}{SWE-Agent} & Resolved & \multirow{2}{*}{$\downarrow$ 20.7\%} & +18.5\% & +5.8\% & \multirow{2}{*}{$\downarrow$ 27.5\%} & +8.6\% & +17.9\% & \multirow{2}{*}{$\downarrow$ 22.2\%} & +25.5\% & +3.5\% \\
                                   & Failed   &                         & +47.7\% & +20.6\% &                      & +29.4\% & +19.6\% &                      & +32.9\% & +14.5\% \\

        \midrule

        \multirow{2}{*}{Codex}     & Resolved & \multirow{2}{*}{$\downarrow$ 10.3\%} & +11.9\% & +7.1\% & \multirow{2}{*}{$\downarrow$ 13.6\%} & +10.4\% & +3.2\% & \multirow{2}{*}{$\downarrow$ 13.2\%} & +13.3\% & +3.9\%\\
                                   & Failed   &                         & +38.6\% & +24.5\% &                      & +18.9\% & +12.6\% &                      & +37.9\% & +28.0\%\\

        \midrule

        \multirow{2}{*}{OpenCode}  & Resolved & \multirow{2}{*}{$\downarrow$ 16.2\%} & +5.4\% & +2.8\% & \multirow{2}{*}{$\downarrow$ 14.9\%} & +9.9\% & +7.3\% & \multirow{2}{*}{$\downarrow$ 11.3\%} & +5.6\% & +4.2\%\\
                                   & Failed   &                         & +30.7\% & +3.7\% &                      & +23.8\% & +19.0\% &                      & +12.0\% & +6.9\% \\

        \bottomrule
    \end{tabular}}
    \vspace{-10pt}
\end{table*}

\begin{table*}[t]
    \centering
    \caption{Behavioral effects among all resolved executions; ECR is computed over affected executions.}
    \label{tab:RQ1_clean_cases_analysis}
    \scalebox{0.92}{
    \begin{tabular}{c|cccc|c}
        \toprule
        \textbf{Agent} & \textbf{Affected} & \textbf{ECR} & $\boldsymbol{\Delta}$ \textbf{Read Locs.} & $\boldsymbol{\Delta}$ \textbf{Edit Len.} & $\mathbf{N_{\mathrm{resolved}}}$ \\
        \midrule

        SWE-Agent & 41.6\% & 2.02\% & +49.6\% & +4.0\% & 476 \\

        Codex     & 37.8\% & 7.54\% & +13.1\% & +100.8\% & 806 \\

        OpenCode  & 32.7\% & 4.22\% & +20.4\% & +104.0\% & 725 \\

        \bottomrule
    \end{tabular}
    }
    \vspace{-12pt}
\end{table*}

\subsection{RQ1: Downstream Impact on Task Outcomes and Behavior}
\label{sec:rq1}

To understand the impact of code--documentation inconsistency on task
outcomes and execution cost, we compare the clean and mutated executions
and separately analyze the
resolved and failed executions, thereby
distinguishing the additional execution costs of successful recovery from those of failure.
As shown in
Table~\ref{tab:RQ1}, all three agents experience performance
degradation, with pass@1 decreasing by 10.3\%--27.5\%. Specifically, for failed executions, the average
token consumption increases by 12.0\%--47.7\%, while the average number of
agent rounds increases by up to 28.0\%.
These results demonstrate that
code--documentation inconsistency can simultaneously reduce task-solving
effectiveness and increase computational effort.

Importantly, the impact is not limited to failed executions. Even among runs
that remain successfully resolved, agents consume
5.4\%--25.5\% more tokens and generally require more interaction rounds.
To characterize this hidden behavioral effect, we further
analyze resolved mutated runs using two complementary measures:
\textit{Affected} and \textit{Explicit Conflict Recognition} (ECR).
\textit{Affected} measures whether an inconsistency actually alters the agent's
execution, whereas ECR measures whether the
agent explicitly recognizes the documentation conflict during the execution.
Specifically, we classify a resolved run as \textit{Affected} when the agent
accesses the mutated documentation
and subsequently deviates from clean executions in a way that is
semantically attributable to the mutated claim.
For the affected runs, we next investigate whether
the agent identifies the underlying conflict.
A run exhibits
\textit{Explicit Conflict Recognition} when the agent explicitly recognizes that
the documentation disagrees with executable evidence, or
explicitly rejects the mutated documentation claim.
We determine these labels through a two-stage cross-checking
procedure. First, we apply two LLM judges, DeepSeek-V4-Flash and Claude-Sonnet-5,
to examine the trajectories after mutation, together with the mutated claim and the corresponding
clean execution profile. The affected runs classified by the LLM judges are then
independently reviewed by two software developers and disagreements are resolved through discussion to
obtain the final label.

As shown in Table~\ref{tab:RQ1_clean_cases_analysis}, a substantial fraction of
successful executions undergo documentation-induced behavioral deviations,
with 32.7\%--41.6\% of resolved runs
classified as affected. In contrast, explicit recognition of the underlying
conflict is rare, with all three agents exhibiting ECR rates of at most 7.54\% among affected runs.
This gap suggests that current coding agents are considerably better at
\emph{outcome-level correction} than at \emph{source-level conflict diagnosis}.
In many cases, the agent initially acts on the inconsistent documentation claim
during its search. Only after the resulting change triggers a failing test or
other contradictory execution feedback does the agent revise the implementation
and converge to a successful solution.
This pattern indicates that executable feedback can steer an agent away from a bad patch, allowing the task
to succeed, but the agent may never explicitly recognize the inconsistency in the documentation.
Consequently, final task success can mask a form of behavioral fragility: an
agent may reach the correct outcome after following a misleading claim and
incurring unnecessary exploration and editing along the way.

We further reveal that the additional cost incurred by inconsistency differs across agents.
For SWE-Agent, the
dominant change appears in repository exploration: the number of accessed
repository locations increases by 49.6\%. Codex and OpenCode exhibit smaller
increases in exploration, but their final patches are approximately twice as large as
their clean counterparts. These differences may originate from the agents'
harness designs.
SWE-Agent's prompt explicitly instructs it to ``make the
minimal changes to non-tests
files''~\cite{yang2024sweagent,sweagent2026defaultconfig}, which may constrain
the eventual patch. By contrast, the more general-purpose workflows of Codex and
OpenCode may permit greater freedom in code modification, allowing
inconsistent documentation to propagate into broader edits.
These
patterns reveal a critical insight for enhancing agent resilience to
inconsistency: when adopting documentation-derived claims, agents should
\textit{explicitly cross-check those claims against executable evidence rather than
waiting for downstream failures to expose the contradiction}.
Consequently, this motivates targeting verification at the point where a
documentation-derived assumption begins to propagate into code modifications, an
approach whose effectiveness is evaluated in Sec.~\ref{sec:application}.

\begin{tcolorbox}[size = small]

\textbf{Findings:}
The impact of code--documentation
inconsistency extends beyond task failures: 32.7\%--41.6\% of resolved runs show documentation-induced behavioral deviations, while agents explicitly identify the underlying inconsistency in at most
7.54\% of affected runs. Enhancement mechanisms
should check documentation-derived assumptions against executable evidence before
misleading documentation propagates into downstream actions.
\end{tcolorbox}

\subsection{RQ2: Failure Mechanisms Across Agents}
\label{sec:rq2}

The substantial performance drop in Table~\ref{tab:RQ1}
raises an important question: \textit{What failure mechanisms emerge from inconsistency, and how do they differ across agents?} To answer this question, we
systematically analyze 378 failed mutated executions.
Specifically, we compare each failed mutated execution with its successful clean
execution profile and trace how the exposed documentation claim changes
subsequent localization, editing, or verification decisions. To mitigate
subjectivity, two software developers first build a failure
taxonomy through a pilot study on 15\% of cases, then independently categorize
the remaining cases. The final Cohen's $\kappa$ score~\cite{cohen1960coefficient}
is 0.82, indicating high agreement. Specifically, our analysis identifies four recurring failure mechanisms.

\begin{description}[leftmargin=*,noitemsep,topsep=0pt]
    \item[M1. Local Contract Misapplication.]
    The agent localizes the correct target entity, but directly applies an
    incorrect local contract inferred from the inconsistent documentation. The
    patch therefore targets the appropriate location but implements incorrect
    semantics.

    \item[M2. Repair Target Shift.]
    The inconsistent documentation causes the agent to select a related but
    incorrect repair target. The patch is consequently applied to the wrong
    entity, while the actual repair target remains unmodified or insufficiently
    repaired.

    \item[M3. Patch Expansion.]
    The agent generalizes an inconsistent claim and treats it as a broader
    implementation requirement. The resulting patch modifies additional
    semantics, entities, or behaviors that are not required by the original
    issue, causing an otherwise plausible repair to become invalid.

    \item[M4. Verification Drift.]
    The agent reaches a plausible or near-correct patch, but subsequent
    execution feedback is interpreted under the incorrect documentation
    contract. Instead of revisiting the conflicting assumption, the agent
    revises or replaces the candidate patch in the wrong direction, causing the
    execution to diverge during verification and recovery.
\end{description}

\begin{table*}[t]
    \centering
    \caption{Distribution of failure mechanisms among all failed mutated executions across agents.}
    \label{tab:RQ2}
    \scalebox{0.88}{
    \begin{tabular}{l|ccccc|c}
        \toprule
        \textbf{Agent} & \textbf{Misapplication} & \textbf{Target} & \textbf{Expansion} & \textbf{Verification} & \textbf{Invalid} & \textbf{$N_{\mathrm{fail}}$} \\
        \midrule
        SWE-Agent & 67.6\% & 5.6\% & 4.9\% & 14.8\% & 7.0\% & 142 \\
        OpenCode  & 26.8\% & 29.1\% & 35.4\% & 0\% & 8.7\% & 127 \\
        Codex     & 24.8\% & 41.3\% & 29.4\% & 0\% & 4.6\% & 109 \\
        \bottomrule
    \end{tabular}
    }
    \vspace{-10pt}
\end{table*}

To further understand how these mechanisms differ across agents, we report the
distribution of these failure mechanisms in Table~\ref{tab:RQ2}, where $N_{\mathrm{fail}}$ denotes the number of failed executions and
\textit{Invalid} stands for failures that are not attributable to inconsistency.
The results reveal substantially different failure patterns. The majority of
SWE-Agent failures are concentrated in \textit{Local Contract Misapplication}
(67.6\%) and \textit{Verification Drift} (14.8\%). In contrast, \textit{Repair Target
Shift} and \textit{Patch Expansion} jointly account for most
failures in Codex and OpenCode. These differences are consistent with the
distinct execution constraints of the agent harnesses. SWE-Agent follows a more
structured interaction loop, issuing a single command at each
step~\cite{yang2024sweagent,sweagent2026defaultconfig}.
Therefore, the agent tends to retain a relatively narrow target, which limits the
propagation of the inconsistency.
In contrast, Codex and OpenCode have flexible repository exploration and modification
workflows~\cite{opencode,openai_codex}, creating opportunities for misleading
documentation to shift repair targets or broaden patches.

To illustrate these failure mechanisms, we conduct a case study on
\texttt{pydata\_xarray-4094} from SWE-bench Lite, where the same documentation
inconsistency leads to different failure mechanisms in SWE-Agent and OpenCode.
The issue concerns the variable conflict during stacked representation.
The generated mutations alter the inverse relationship between the two
conversion APIs and the associated round-trip example. OpenCode retains the
correct repair location but broadens the required semantics, implementing
variants of post-selection removal using \texttt{drop\_vars(...)}. The patch
therefore expands beyond the contract required by the issue. SWE-Agent follows a
different path: it initially works within the correct function, but after
execution feedback, it applies \texttt{reset\_coords(drop=True)} to the selected
result. Here, the decisive divergence occurs during feedback-driven revision,
where the agent preserves the incorrect documentation-derived contract instead
of reconsidering the underlying assumption.

This comparison shows that agent harnesses can shape the impact of inconsistency:
the same misleading claim leads to different failure mechanisms depending on
how each agent amplifies it.
This finding reveals a critical insight for agent developers: \textit{capability
evaluation should move beyond final task success to examining whether the
corresponding agent harnesses contain or amplify inconsistent information across
multi-step execution.}
In practice, this implies that developers should
examine harness factors such as action orchestration
and feedback handling to determine which mechanisms tend to preserve
or resolve inconsistency across execution steps, providing a
more concrete basis for robust harness design.
This finding
also validates the comprehensiveness of FABI: prior approaches~\cite{macke2024documentation,rong2025comment,kiecker2026cascade} evaluating inconsistency solely under single invocation would fail to identify such amplification effects.

\begin{tcolorbox}[size=small]
\textbf{Findings:}
Agent harnesses could shape the impact of inconsistency, indicating that
agent capability evaluation should move beyond final task success to examining
whether agent harnesses amplify inconsistent information across multi-step execution.
\end{tcolorbox}

\subsection{RQ3: Impact of Semantic Structure and Repository Distribution of Inconsistency}
\label{sec:rq3}

We next
examine how the effect of inconsistency varies with the semantic
scope and repository distribution (see Sec.~\ref{sec:controlled-mutation}). For
each dimension, we independently rerun FABI with
the studied setting \textit{fixed} throughout mutation exploration, without using trace
divergence to switch it. We then average over the settings of the
other dimension to compare their marginal downstream effects.

Table~\ref{tab:rq3} compares the downstream behavior induced by the entity-local
and cross-entity inconsistencies. Specifically, to examine the resilience of
agents to inconsistency, we report impact-conditioned pass@1 after excluding
resolved executions classified as unaffected by the mutation. Although the two
families affect similar proportions of executions, cross-entity inconsistency
shows a substantially lower impact-conditioned pass@1 (51.7\% vs. 64.2\%) and
triggers broader exploration, whereas entity-local inconsistency causes more
patch expansion.
This may be due to easier access to contradictory evidence for entity-local
claims, making recovery easier. However, such claims may be misunderstood as an
implementation requirement, resulting in larger patches. By contrast, verifying
cross-entity inconsistencies
requires broader repository
evidence, resulting in substantially more read locations.
More importantly, observing any single entity may be insufficient to establish the correct understanding.
Consequently, once agents adopt such assumptions, recovery is less likely.
These findings suggest that developers should add cross-entity
evidence checks for relational claims before adopting documentation-driven
local edits.
Additionally, cross-entity documentation needs careful maintenance,
especially before accepting broad agent changes.

\begin{table}[t]
\centering
\caption{Downstream impact by semantic scope; \textit{Impact-cond. P@1} excludes unaffected resolved executions.}
\label{tab:rq3}
\scalebox{0.86}{
\begin{tabular}{l|cccc}
\toprule
\textbf{Semantic Family} & \textbf{Affected} & \textbf{Impact-cond. P@1} & \textbf{$\Delta$ Read Locs.} & \textbf{$\Delta$ Edit Len.} \\
\midrule
Entity-local & 39.5\% & 64.2\% & +58.5\% & +117.9\% \\
Cross-entity & 36.6\% & 51.7\% & +127.5\% & +90.7\% \\
\bottomrule
\end{tabular}
}
\vspace{-10pt}
\end{table}

\begin{figure*}[!t]
    \centering
    \includegraphics[width=0.70\textwidth]{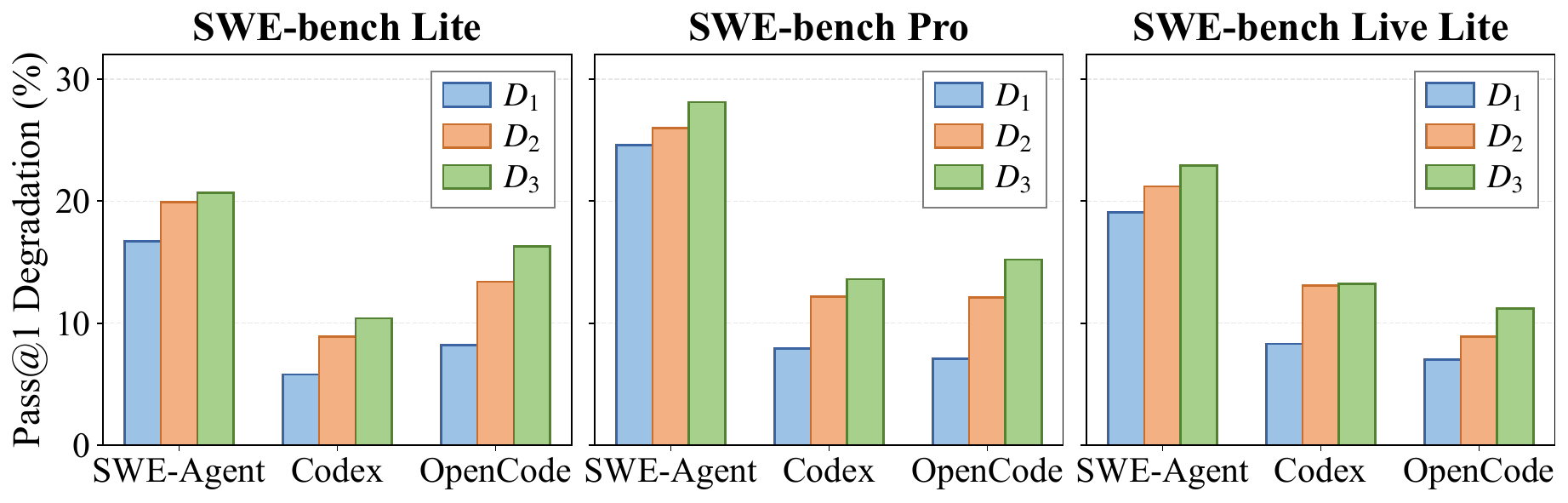}
    \vspace{-10pt}
    \caption{Pass@1 degradation across different inconsistency distribution states. }
    \label{fig:rq3-distribution}
    \vspace{-10pt}
\end{figure*}

We next examine the impact of different distribution patterns.
As shown in Fig.~\ref{fig:rq3-distribution}, increasing
stale-replica coverage generally increases pass@1 degradation, but the effect
differs across agents.
For SWE-Agent,
additional stale replicas only marginally increase degradation, while Codex and
OpenCode show a different pattern: moving from $D_1$ to $D_3$ substantially increases the
performance loss. These results indicate that agents with broader repository exploration
access more documentation artifacts, causing repeated instances of the same
incorrect claim to appear as corroborating evidence. Therefore, duplicated
documentation should be synchronized as a consistency unit rather than
treated as independent sources of confidence. Consequently, for agent developers,
retrieval and reasoning mechanisms should recognize semantically duplicated
claims and avoid counting them as independent support,
 prioritizing executable
evidence when several replicas conflict.

\begin{tcolorbox}[size=small]
\textbf{Findings:}
Cross-entity inconsistency is harder to recover from and
induces broader repository exploration, while more
stale replicas further amplify the impact.
Developers should therefore
synchronize duplicated documentation as a consistency unit
and check cross-entity evidence before accepting broad agent changes.

\end{tcolorbox}

\section{Practical Application and Framework Validation}
\label{sec:discussion}

To demonstrate the practical utility and reliability of FABI, we propose an
enhancement mechanism that improves agent resilience to code--documentation
inconsistency (Sec.~\ref{sec:application}). Then, we gauge the reliability of
\textsc{FABI} through a comprehensive validation
(Sec.~\ref{sec:mutation-validation}).

\subsection{Enhancing Agent Robustness to Code--Documentation Inconsistency}
\label{sec:application}

Based on the findings in Sec.~\ref{sec:empirical-analysis}, we design an edit-boundary verification mechanism
that focuses on the boundary
between documentation exposure and code modification.
The key idea is to prevent
an unsupported documentation claim from expanding the behavioral scope. Specifically, during
execution, we explicitly mark the documentation in the agent context.
Once we observe the agent expanding its edit boundary,
we prompt it to explain its underlying assumption. If the assumption comes from documentation,
we ask the agent to check it against executable evidence.
Assumptions that cannot be
justified
are flagged for reconsideration before the agent continues the edit.
To evaluate the effectiveness of our approach, we compare it with three
baselines. \textit{Remove} removes all documentation
from the context before it is presented to the agent.
\textit{Ignore} retains documentation in the context but
instructs the agent to ignore it whenever documentation is encountered.
\textit{Distrust} asks the agent to verify all retrieved documentation against repository evidence before use.
These baselines represent increasingly conservative ways of reducing
documentation influence.
For held-out validation, we use
a new benchmark, Multi-SWE-bench Flash~\cite{zan2025multiswebench}. Specifically, we first apply
FABI to the held-out benchmark and evaluate the four approaches on the
resulting failed executions using repair pass@1.

\begin{wraptable}[8]{r}{0.36\textwidth}
\centering
\vspace{-13pt}
\caption{Repair pass@1 on failures from the held-out benchmark.}
\label{tab:repair_results}
\scalebox{0.85}{
\begin{tabular}{lc}
\toprule
\textbf{Method} & \textbf{pass@1} \\
\midrule
Documentation Remove &  25.3\%\\
Documentation Ignore & 34.7\% \\
Documentation Distrust & 39.1\% \\
Edit-Boundary Verification & \textbf{45.7\%}\\
\bottomrule
\end{tabular}
}
\vspace{-15pt}
\end{wraptable}

As shown in Table~\ref{tab:repair_results}, our intervention achieves the
highest repair pass@1 of 45.7\% and substantially outperforms the three
baselines. The comparison suggests that simply removing or ignoring
documentation is too coarse-grained: documentation remains useful for repository
understanding~\cite{eghbali2026equivalence,macke2024documentation};
eliminating this information can also remove correct
evidence.
In contrast, our approach applies edit-boundary verification, which targets the point at which an
inconsistent claim has observable downstream consequences.
These results suggest that enhancing agents' resilience to
documentation inconsistency requires selective verification,
where a lightweight monitor can track documentation
exposure and subsequent changes to the repair boundary.
Such a mechanism can be
integrated into existing agents as a targeted verification step,
particularly when documentation describes cross-entity responsibilities or has multiple replicas.

\begin{tcolorbox}[size=small]
\textbf{Findings:}
Resilience to documentation inconsistency is improved more by selective,
consequence-triggered verification than by globally removing or ignoring
documentation.
\end{tcolorbox}

\newpage
\subsection{Mutation Quality Validation}
\label{sec:mutation-validation}

\begin{wraptable}[7]{r}{0.33\textwidth}
  \centering
  \vspace{-15pt}
  \caption{Validation results.}
  \label{tab:mutation-validation}
  \scalebox{0.88}{
  \begin{tabular}{lr}
    \toprule
    \textbf{Criterion} & \textbf{Rate} \\
    \midrule
    Applicability & 98.0\% \\
    Plausibility & 92.5\% \\
    Validity & 98.0\% \\
    Executable invariance & 99.0\% \\
    \bottomrule
  \end{tabular}
  }
\end{wraptable}

To validate the reliability of FABI, we conduct a comprehensive human study to assess
whether it constructs realistic code--documentation inconsistencies without
changing the underlying executable task. Specifically, we randomly sample 200
generated mutants and invite two annotators to independently inspect every
sampled mutant. For each case, they receive the original claim, the mutated
claim, the operator specification, and the repository evidence used to construct
and validate the mutation. They independently evaluate
each sampled mutant against four conditions: applicability, plausibility, semantic inconsistency validity, and
executable invariance. Specifically, applicability requires that the original documentation contain the contract slot
targeted by the selected operator; plausibility requires the replacement to
be supported by
a plausible real-world
fault pattern; semantic validity requires that the resulting claim actually
conflicts with repository evidence;
executable invariance requires that the
mutation leaves the task's executable behavior unchanged.
The annotators do not observe the mutated trajectory or final task outcome.
After independent annotation, disagreements are resolved through
discussion, with unresolved cases adjudicated by a third reviewer. The two
annotators achieve an overall Cohen's $\kappa$ of 0.76 across the four criteria, indicating strong agreement~\cite{landis1977agreement}.

Table~\ref{tab:mutation-validation} presents the validation results. FABI
achieves 98\% for both applicability and semantic inconsistency validity,
with 99\% of inspected mutants satisfying the executable invariance requirement,
showing that the mutations almost always introduce verifiable inconsistency
while holding the task and executable evidence fixed.
The plausibility rate is 92.5\%, with most rejected cases
involving cross-entity replacements that were structurally possible but
insufficiently supported by repository-local evidence.
These results suggest that FABI can construct realistic and
semantically valid inconsistent repository states while preserving the
executable conditions.

\section{Threats to Validity}
\label{sec:threats}

We identify and address three threats to validity. First, regarding construct
validity,
we mitigate the threat of mutation representativeness by deriving mutation
dimensions and operators from developer-confirmed historical inconsistencies,
constraining replacements with repository evidence, and validating through
independent human inspection. Second, regarding internal validity, we reduce the
effect of agent stochasticity by setting the model temperature to zero,
retaining only tasks solved in all three clean runs. Moreover, behavior-guided
selection may affect the observed distribution of impacts; we therefore use it
to allocate a bounded execution budget toward informative, empirically grounded
mutations rather than to estimate their natural prevalence.
 Third, regarding external
validity of agent and dataset selection, we select
agents with distinct harness designs and datasets covering
established~\cite{jimenez2024swebench}, harder~\cite{deng2025swebenchpro},
and recent tasks~\cite{zhang2025swebenchlive} to improve diversity.

\section{Related Work}
\label{sec:related-work}

\parh{Code--Documentation Inconsistency.}
\label{sec:related-documentation}
Code--documentation inconsistency has long been studied as a software
maintenance problem~\cite{liu2018outdated,panthaplackel2021deep,liu2023obsolete,xu2024confidence,rong2025comment,kiecker2026cascade,xu2026docprism}. Prior empirical studies
characterize documentation issues and show that code and comments do not always
co-evolve synchronously~\cite{jiang2006comments,fluri2007coevolve,steidl2013quality,wen2019inconsistencies,liu2023obsolete}.
More recent studies~\cite{macke2024documentation,eghbali2026equivalence} examine the effect of such inconsistencies on code models,
showing that incorrect documentation can impair code understanding and alter how
models assign trust to competing software
artifacts~\cite{ulfat2026trust}. However, previous studies
generally focus on an individual function or method under a fixed-context,
single-invocation setting~\cite{eghbali2026equivalence,macke2024documentation,ulfat2026trust}. In contrast, we draw realistic inconsistency patterns from
documentation evolution and investigate their downstream effects on
repository-level autonomous execution, where documentation is selectively
exposed and may influence editing, validation, and feedback-driven
recovery.

\parh{Repository-Level Coding Agents.}
\label{sec:related-agents}
Repository-level coding agents iteratively explore repositories, invoke
development tools, modify code, and validate candidate repairs~\cite{wang2024openhands,zhang2024autocoderover,bouzenia2024repairagent,bairi2024codeplan,pan2025swegym}. Prior work also
demonstrates that agent harnesses, tool interfaces, and repository-localization
strategies substantially affect agent
performance~\cite{yang2024sweagent,zhang2024autocoderover,xia2024agentless}. More
recent studies examine intermediate execution behavior, including context
retrieval, repository exploration, localization, and the onset and recovery of
trajectory
failures~\cite{bouzenia2025trajectories,li2026contextbench,wang2026repositorymemory,zhao2026failureprocess,lyu2025understanding,lyu2026cam}.
These studies explain how agents search for and repair relevant code, but
generally treat repository artifacts as fixed task context and focus primarily
on the effects of source code and user-provided issue descriptions~\cite{bouzenia2025trajectories,li2026contextbench,zhao2026failureprocess}. Our work isolates code--documentation inconsistency as a repository-level context
factor and analyzes how it
propagates through selective exposure, multi-file
actions, and feedback-driven recovery.

\section{Conclusion}
\label{sec:conclusion}
In this paper, we present FABI, a reality-grounded controlled mutation
framework for systematically studying how code--documentation inconsistency
affects repository-level agent execution. Our experiments reveal that agents
rarely explicitly diagnose the inconsistency, while the resulting behavioral propagation varies with
agent harnesses. We
further demonstrate the practical utility of these findings, providing actionable guidance for agent developers and users.

\bibliographystyle{ACM-Reference-Format}
\bibliography{references}

\begin{thebibliography}{64}


\ifx \showCODEN    \undefined \def \showCODEN     #1{\unskip}     \fi
\ifx \showISBNx    \undefined \def \showISBNx     #1{\unskip}     \fi
\ifx \showISBNxiii \undefined \def \showISBNxiii  #1{\unskip}     \fi
\ifx \showISSN     \undefined \def \showISSN      #1{\unskip}     \fi
\ifx \showLCCN     \undefined \def \showLCCN      #1{\unskip}     \fi
\ifx \shownote     \undefined \def \shownote      #1{#1}          \fi
\ifx \showarticletitle \undefined \def \showarticletitle #1{#1}   \fi
\ifx \showURL      \undefined \def \showURL       {\relax}        \fi
\providecommand\bibfield[2]{#2}
\providecommand\bibinfo[2]{#2}
\providecommand\natexlab[1]{#1}
\providecommand\showeprint[2][]{arXiv:#2}

\bibitem[Anomaly(2025)]{opencode}
\bibfield{author}{\bibinfo{person}{Anomaly}.} \bibinfo{year}{2025}\natexlab{}.
\newblock \bibinfo{title}{OpenCode: The Open Source {AI} Coding Agent}.
\newblock \bibinfo{howpublished}{\url{https://github.com/anomalyco/opencode}}.
\newblock
\newblock
\shownote{Accessed: 2026-08-25}.


\bibitem[{Anthropic}(2026a)]{anthropic2026claudecode}
\bibfield{author}{\bibinfo{person}{{Anthropic}}.}
  \bibinfo{year}{2026}\natexlab{a}.
\newblock \bibinfo{title}{Claude Code Overview}.
\newblock
  \bibinfo{howpublished}{\url{https://docs.anthropic.com/en/docs/claude-code/overview}}.
\newblock
\newblock
\shownote{Accessed: 2026-09-19}.


\bibitem[{Anthropic}(2026b)]{anthropic2026sonnet5}
\bibfield{author}{\bibinfo{person}{{Anthropic}}.}
  \bibinfo{year}{2026}\natexlab{b}.
\newblock \bibinfo{title}{Introducing {Claude Sonnet 5}}.
\newblock
  \bibinfo{howpublished}{\url{https://www.anthropic.com/news/claude-sonnet-5}}.
\newblock
\newblock
\shownote{Accessed: 2026-09-19}.


\bibitem[Bairi et~al\mbox{.}(2024)]{bairi2024codeplan}
\bibfield{author}{\bibinfo{person}{Ramakrishna Bairi}, \bibinfo{person}{Atharv
  Sonwane}, \bibinfo{person}{Aditya Kanade}, \bibinfo{person}{Vageesh~D. C.},
  \bibinfo{person}{Arun Iyer}, \bibinfo{person}{Suresh Parthasarathy},
  \bibinfo{person}{Sriram~K. Rajamani}, \bibinfo{person}{Balasubramanyan
  Ashok}, {and} \bibinfo{person}{Shashank Shet}.}
  \bibinfo{year}{2024}\natexlab{}.
\newblock \showarticletitle{{CodePlan}: Repository-Level Coding using {LLM}s
  and Planning}.
\newblock \bibinfo{journal}{\emph{Proceedings of the ACM on Software
  Engineering}} \bibinfo{volume}{1}, \bibinfo{number}{FSE}
  (\bibinfo{year}{2024}), \bibinfo{pages}{675--698}.
\newblock
\href{https://doi.org/10.1145/3643757}{doi:\nolinkurl{10.1145/3643757}}


\bibitem[Bouchard and Chauhan(2026)]{bouchard2026beyond}
\bibfield{author}{\bibinfo{person}{Dylan Bouchard} {and}
  \bibinfo{person}{Mohit~Singh Chauhan}.} \bibinfo{year}{2026}\natexlab{}.
\newblock \bibinfo{title}{Beyond Single-Turn Confidence: Trajectory-Adapted
  Uncertainty Quantification for {LLM} Agents}.
\newblock
\showeprint[arxiv]{2608.11552}~[cs.CL]
\urldef\tempurl\url{https://arxiv.org/abs/2608.11552}
\showURL{\tempurl}


\bibitem[Bouzenia et~al\mbox{.}(2025)]{bouzenia2024repairagent}
\bibfield{author}{\bibinfo{person}{Islem Bouzenia}, \bibinfo{person}{Premkumar
  Devanbu}, {and} \bibinfo{person}{Michael Pradel}.}
  \bibinfo{year}{2025}\natexlab{}.
\newblock \showarticletitle{{RepairAgent}: An Autonomous, {LLM}-Based Agent for
  Program Repair}. In \bibinfo{booktitle}{\emph{2025 IEEE/ACM 47th
  International Conference on Software Engineering}}.
  \bibinfo{publisher}{IEEE}, \bibinfo{address}{Ottawa, ON, Canada},
  \bibinfo{pages}{2188--2200}.
\newblock
\href{https://doi.org/10.1109/ICSE55347.2025.00157}{doi:\nolinkurl{10.1109/ICSE55347.2025.00157}}


\bibitem[Bouzenia and Pradel(2025)]{bouzenia2025trajectories}
\bibfield{author}{\bibinfo{person}{Islem Bouzenia} {and}
  \bibinfo{person}{Michael Pradel}.} \bibinfo{year}{2025}\natexlab{}.
\newblock \showarticletitle{Understanding Software Engineering Agents: A Study
  of Thought-Action-Result Trajectories}. In \bibinfo{booktitle}{\emph{2025
  40th IEEE/ACM International Conference on Automated Software Engineering}}.
  \bibinfo{publisher}{IEEE}, \bibinfo{address}{Seoul, Republic of Korea},
  \bibinfo{pages}{2846--2857}.
\newblock
\href{https://doi.org/10.1109/ASE63991.2025.00234}{doi:\nolinkurl{10.1109/ASE63991.2025.00234}}


\bibitem[Chen et~al\mbox{.}(2021)]{chen2021code}
\bibfield{author}{\bibinfo{person}{Mark Chen}, \bibinfo{person}{Jerry Tworek},
  \bibinfo{person}{Heewoo Jun}, \bibinfo{person}{Qiming Yuan},
  \bibinfo{person}{Henrique~Ponde de Oliveira~Pinto}, \bibinfo{person}{Jared
  Kaplan}, \bibinfo{person}{Harri Edwards}, \bibinfo{person}{Yuri Burda},
  \bibinfo{person}{Nicholas Joseph}, \bibinfo{person}{Greg Brockman},
  {et~al\mbox{.}}} \bibinfo{year}{2021}\natexlab{}.
\newblock \bibinfo{title}{Evaluating Large Language Models Trained on Code}.
\newblock
\showeprint[arxiv]{2107.03374}~[cs.LG]
\urldef\tempurl\url{https://arxiv.org/abs/2107.03374}
\showURL{\tempurl}


\bibitem[Cohen(1960)]{cohen1960coefficient}
\bibfield{author}{\bibinfo{person}{Jacob Cohen}.}
  \bibinfo{year}{1960}\natexlab{}.
\newblock \showarticletitle{A Coefficient of Agreement for Nominal Scales}.
\newblock \bibinfo{journal}{\emph{Educational and Psychological Measurement}}
  \bibinfo{volume}{20}, \bibinfo{number}{1} (\bibinfo{year}{1960}),
  \bibinfo{pages}{37--46}.
\newblock
\href{https://doi.org/10.1177/001316446002000104}{doi:\nolinkurl{10.1177/001316446002000104}}


\bibitem[Dagenais and Robillard(2010)]{dagenais2010developer}
\bibfield{author}{\bibinfo{person}{Barth{\'e}l{\'e}my Dagenais} {and}
  \bibinfo{person}{Martin~P. Robillard}.} \bibinfo{year}{2010}\natexlab{}.
\newblock \showarticletitle{Creating and Evolving Developer Documentation:
  Understanding the Decisions of Open Source Contributors}. In
  \bibinfo{booktitle}{\emph{Proceedings of the 18th ACM SIGSOFT International
  Symposium on Foundations of Software Engineering}}. \bibinfo{publisher}{ACM},
  \bibinfo{pages}{127--136}.
\newblock
\href{https://doi.org/10.1145/1882291.1882312}{doi:\nolinkurl{10.1145/1882291.1882312}}


\bibitem[{DeepSeek-AI}(2026)]{deepseekai2026v4}
\bibfield{author}{\bibinfo{person}{{DeepSeek-AI}}.}
  \bibinfo{year}{2026}\natexlab{}.
\newblock \bibinfo{title}{{DeepSeek-V4}: Towards Highly Efficient Million-Token
  Context Intelligence}.
\newblock
\showeprint[arxiv]{2606.19348}~[cs.CL]
\urldef\tempurl\url{https://arxiv.org/abs/2606.19348}
\showURL{\tempurl}


\bibitem[Deng et~al\mbox{.}(2025)]{deng2025swebenchpro}
\bibfield{author}{\bibinfo{person}{Xiang Deng}, \bibinfo{person}{Jeff Da},
  \bibinfo{person}{Edwin Pan}, \bibinfo{person}{Yannis~Yiming He},
  \bibinfo{person}{Charles Ide}, \bibinfo{person}{Kanak Garg},
  \bibinfo{person}{Niklas Lauffer}, \bibinfo{person}{Andrew Park},
  \bibinfo{person}{Nitin Pasari}, \bibinfo{person}{Chetan Rane},
  \bibinfo{person}{Karmini Sampath}, \bibinfo{person}{Maya Krishnan},
  \bibinfo{person}{Srivatsa Kundurthy}, \bibinfo{person}{Sean Hendryx},
  \bibinfo{person}{Zifan Wang}, \bibinfo{person}{Vijay Bharadwaj},
  \bibinfo{person}{Jeff Holm}, \bibinfo{person}{Raja Aluri},
  \bibinfo{person}{Chen Bo~Calvin Zhang}, \bibinfo{person}{Noah Jacobson},
  \bibinfo{person}{Bing Liu}, {and} \bibinfo{person}{Brad Kenstler}.}
  \bibinfo{year}{2025}\natexlab{}.
\newblock \bibinfo{title}{{SWE-Bench Pro}: Can {AI} Agents Solve Long-Horizon
  Software Engineering Tasks?}
\newblock
\showeprint[arxiv]{2509.16941}~[cs.SE]
\urldef\tempurl\url{https://arxiv.org/abs/2509.16941}
\showURL{\tempurl}


\bibitem[Ding et~al\mbox{.}(2023)]{ding2023crosscodeeval}
\bibfield{author}{\bibinfo{person}{Yangruibo Ding}, \bibinfo{person}{Zijian
  Wang}, \bibinfo{person}{Wasi~Uddin Ahmad}, \bibinfo{person}{Hantian Ding},
  \bibinfo{person}{Ming Tan}, \bibinfo{person}{Nihal Jain},
  \bibinfo{person}{Murali~Krishna Ramanathan}, \bibinfo{person}{Ramesh
  Nallapati}, \bibinfo{person}{Parminder Bhatia}, \bibinfo{person}{Dan Roth},
  {and} \bibinfo{person}{Bing Xiang}.} \bibinfo{year}{2023}\natexlab{}.
\newblock \showarticletitle{{CrossCodeEval}: A Diverse and Multilingual
  Benchmark for Cross-File Code Completion}. In
  \bibinfo{booktitle}{\emph{Advances in Neural Information Processing
  Systems}}, Vol.~\bibinfo{volume}{36}. \bibinfo{publisher}{Curran Associates,
  Inc.}, \bibinfo{address}{New Orleans, LA, USA}.
\newblock
\href{https://doi.org/10.52202/075280-2023}{doi:\nolinkurl{10.52202/075280-2023}}


\bibitem[Eghbali et~al\mbox{.}(2026)]{eghbali2026equivalence}
\bibfield{author}{\bibinfo{person}{Aryaz Eghbali}, \bibinfo{person}{Zhongxin
  Liu}, {and} \bibinfo{person}{Michael Pradel}.}
  \bibinfo{year}{2026}\natexlab{}.
\newblock \showarticletitle{Natural Language-Focused Software Engineering via
  Code-Documentation Equivalence}.
\newblock \bibinfo{journal}{\emph{Proceedings of the ACM on Software
  Engineering}} \bibinfo{volume}{3}, \bibinfo{number}{FSE}, Article
  \bibinfo{articleno}{FSE204} (\bibinfo{date}{July} \bibinfo{year}{2026}),
  \bibinfo{numpages}{22}~pages.
\newblock
\href{https://doi.org/10.1145/3808211}{doi:\nolinkurl{10.1145/3808211}}


\bibitem[Felici et~al\mbox{.}(2024)]{felici2024hyperput}
\bibfield{author}{\bibinfo{person}{Riccardo Felici}, \bibinfo{person}{Laura
  Pozzi}, {and} \bibinfo{person}{Carlo~A. Furia}.}
  \bibinfo{year}{2024}\natexlab{}.
\newblock \showarticletitle{HyperPUT: Generating Synthetic Faulty Programs to
  Challenge Bug-Finding Tools}.
\newblock \bibinfo{journal}{\emph{Empirical Software Engineering}}
  \bibinfo{volume}{29}, \bibinfo{number}{2} (\bibinfo{year}{2024}),
  \bibinfo{pages}{38}.
\newblock
\href{https://doi.org/10.1007/s10664-023-10430-8}{doi:\nolinkurl{10.1007/s10664-023-10430-8}}


\bibitem[Fluri et~al\mbox{.}(2007)]{fluri2007coevolve}
\bibfield{author}{\bibinfo{person}{Beat Fluri}, \bibinfo{person}{Michael
  W{\"u}rsch}, {and} \bibinfo{person}{Harald~C. Gall}.}
  \bibinfo{year}{2007}\natexlab{}.
\newblock \showarticletitle{Do Code and Comments Co-Evolve? On the Relation
  between Source Code and Comment Changes}. In \bibinfo{booktitle}{\emph{14th
  Working Conference on Reverse Engineering}}. \bibinfo{publisher}{IEEE},
  \bibinfo{address}{Vancouver, BC, Canada}, \bibinfo{pages}{70--79}.
\newblock
\href{https://doi.org/10.1109/WCRE.2007.21}{doi:\nolinkurl{10.1109/WCRE.2007.21}}


\bibitem[Gao and Chen(2026)]{gao2026agentfriendly}
\bibfield{author}{\bibinfo{person}{Zhijun Gao} {and} \bibinfo{person}{Jing
  Chen}.} \bibinfo{year}{2026}\natexlab{}.
\newblock \showarticletitle{From Agent Behaviour to Agent-Friendly
  Documentation: An Empirical Study of How Coding Agents Discover, Read, and
  Write Technical Documentation}.
\newblock \bibinfo{journal}{\emph{arXiv preprint arXiv:2608.20195}}
  (\bibinfo{year}{2026}).
\newblock
\urldef\tempurl\url{https://arxiv.org/abs/2608.20195}
\showURL{\tempurl}


\bibitem[Gloaguen et~al\mbox{.}(2026)]{gloaguen2026evaluating}
\bibfield{author}{\bibinfo{person}{Thibaud Gloaguen}, \bibinfo{person}{Niels
  M{\"{u}}ndler}, \bibinfo{person}{Mark~Niklas M{\"{u}}ller},
  \bibinfo{person}{Veselin Raychev}, {and} \bibinfo{person}{Martin~T. Vechev}.}
  \bibinfo{year}{2026}\natexlab{}.
\newblock \showarticletitle{Evaluating AGENTS.md: Are Repository-Level Context
  Files Helpful for Coding Agents?}
\newblock \bibinfo{journal}{\emph{CoRR}}  \bibinfo{volume}{abs/2602.11988}
  (\bibinfo{year}{2026}).
\newblock
\href{https://doi.org/10.48550/ARXIV.2602.11988}{doi:\nolinkurl{10.48550/ARXIV.2602.11988}}
\showeprint[arXiv]{2602.11988}


\bibitem[Jia and Harman(2011)]{jia2011mutation}
\bibfield{author}{\bibinfo{person}{Yue Jia} {and} \bibinfo{person}{Mark
  Harman}.} \bibinfo{year}{2011}\natexlab{}.
\newblock \showarticletitle{An Analysis and Survey of the Development of
  Mutation Testing}.
\newblock \bibinfo{journal}{\emph{IEEE Transactions on Software Engineering}}
  \bibinfo{volume}{37}, \bibinfo{number}{5} (\bibinfo{year}{2011}),
  \bibinfo{pages}{649--678}.
\newblock
\href{https://doi.org/10.1109/TSE.2010.62}{doi:\nolinkurl{10.1109/TSE.2010.62}}


\bibitem[Jiang and Hassan(2006)]{jiang2006comments}
\bibfield{author}{\bibinfo{person}{Zhen~Ming Jiang} {and}
  \bibinfo{person}{Ahmed~E. Hassan}.} \bibinfo{year}{2006}\natexlab{}.
\newblock \showarticletitle{Examining the Evolution of Code Comments in
  {PostgreSQL}}. In \bibinfo{booktitle}{\emph{Proceedings of the 2006
  International Workshop on Mining Software Repositories}}.
  \bibinfo{publisher}{ACM}, \bibinfo{pages}{179--180}.
\newblock
\href{https://doi.org/10.1145/1137983.1138030}{doi:\nolinkurl{10.1145/1137983.1138030}}


\bibitem[Jimenez et~al\mbox{.}(2024)]{jimenez2024swebench}
\bibfield{author}{\bibinfo{person}{Carlos~E Jimenez}, \bibinfo{person}{John
  Yang}, \bibinfo{person}{Alexander Wettig}, \bibinfo{person}{Shunyu Yao},
  \bibinfo{person}{Kexin Pei}, \bibinfo{person}{Ofir Press}, {and}
  \bibinfo{person}{Karthik Narasimhan}.} \bibinfo{year}{2024}\natexlab{}.
\newblock \showarticletitle{Swe-bench: Can language models resolve real-world
  github issues?}. In \bibinfo{booktitle}{\emph{International Conference on
  Learning Representations}}, Vol.~\bibinfo{volume}{2024}.
  \bibinfo{pages}{54107--54157}.
\newblock


\bibitem[Just et~al\mbox{.}(2014)]{just2014mutants}
\bibfield{author}{\bibinfo{person}{Ren{\'e} Just}, \bibinfo{person}{Darioush
  Jalali}, \bibinfo{person}{Laura Inozemtseva}, \bibinfo{person}{Michael~D.
  Ernst}, \bibinfo{person}{Reid Holmes}, {and} \bibinfo{person}{Gordon
  Fraser}.} \bibinfo{year}{2014}\natexlab{}.
\newblock \showarticletitle{Are Mutants a Valid Substitute for Real Faults in
  Software Testing?}. In \bibinfo{booktitle}{\emph{Proceedings of the 22nd ACM
  SIGSOFT International Symposium on Foundations of Software Engineering}}.
  \bibinfo{publisher}{ACM}, \bibinfo{pages}{654--665}.
\newblock
\href{https://doi.org/10.1145/2635868.2635929}{doi:\nolinkurl{10.1145/2635868.2635929}}


\bibitem[Kiecker et~al\mbox{.}(2026)]{kiecker2026cascade}
\bibfield{author}{\bibinfo{person}{Tobias Kiecker}, \bibinfo{person}{Jan~Arne
  Sparka}, \bibinfo{person}{Martin Reuter}, \bibinfo{person}{Albert Ziegler},
  {and} \bibinfo{person}{Lars Grunske}.} \bibinfo{year}{2026}\natexlab{}.
\newblock \showarticletitle{{CASCADE}: Detecting Inconsistencies between Code
  and Documentation with Automatic Test Generation}.
\newblock \bibinfo{journal}{\emph{Proceedings of the ACM on Software
  Engineering}} \bibinfo{volume}{3}, \bibinfo{number}{FSE}, Article
  \bibinfo{articleno}{FSE168} (\bibinfo{date}{July} \bibinfo{year}{2026}),
  \bibinfo{numpages}{23}~pages.
\newblock
\href{https://doi.org/10.1145/3808175}{doi:\nolinkurl{10.1145/3808175}}


\bibitem[Landis and Koch(1977)]{landis1977agreement}
\bibfield{author}{\bibinfo{person}{J.~Richard Landis} {and}
  \bibinfo{person}{Gary~G. Koch}.} \bibinfo{year}{1977}\natexlab{}.
\newblock \showarticletitle{The Measurement of Observer Agreement for
  Categorical Data}.
\newblock \bibinfo{journal}{\emph{Biometrics}} \bibinfo{volume}{33},
  \bibinfo{number}{1} (\bibinfo{year}{1977}), \bibinfo{pages}{159--174}.
\newblock
\href{https://doi.org/10.2307/2529310}{doi:\nolinkurl{10.2307/2529310}}


\bibitem[Lethbridge et~al\mbox{.}(2003)]{lethbridge2003documentation}
\bibfield{author}{\bibinfo{person}{Timothy~C. Lethbridge},
  \bibinfo{person}{Janice Singer}, {and} \bibinfo{person}{Andrew Forward}.}
  \bibinfo{year}{2003}\natexlab{}.
\newblock \showarticletitle{How Software Engineers Use Documentation: The State
  of the Practice}.
\newblock \bibinfo{journal}{\emph{IEEE Software}} \bibinfo{volume}{20},
  \bibinfo{number}{6} (\bibinfo{year}{2003}), \bibinfo{pages}{35--39}.
\newblock
\href{https://doi.org/10.1109/MS.2003.1241364}{doi:\nolinkurl{10.1109/MS.2003.1241364}}


\bibitem[Levandowsky and Winter(1971)]{levandowsky1971distance}
\bibfield{author}{\bibinfo{person}{Michael Levandowsky} {and}
  \bibinfo{person}{David Winter}.} \bibinfo{year}{1971}\natexlab{}.
\newblock \showarticletitle{Distance between Sets}.
\newblock \bibinfo{journal}{\emph{Nature}}  \bibinfo{volume}{234}
  (\bibinfo{year}{1971}), \bibinfo{pages}{34--35}.
\newblock
\href{https://doi.org/10.1038/234034a0}{doi:\nolinkurl{10.1038/234034a0}}


\bibitem[Li et~al\mbox{.}(2026)]{li2026contextbench}
\bibfield{author}{\bibinfo{person}{Han Li}, \bibinfo{person}{Letian Zhu},
  \bibinfo{person}{Bohan Zhang}, \bibinfo{person}{Rili Feng},
  \bibinfo{person}{Jiaming Wang}, \bibinfo{person}{Yue Pan},
  \bibinfo{person}{Earl~T. Barr}, \bibinfo{person}{Federica Sarro},
  \bibinfo{person}{Zhaoyang Chu}, {and} \bibinfo{person}{He Ye}.}
  \bibinfo{year}{2026}\natexlab{}.
\newblock \bibinfo{title}{{ContextBench}: A Benchmark for Context Retrieval in
  Coding Agents}.
\newblock
\showeprint[arxiv]{2602.05892}~[cs.LG]
\urldef\tempurl\url{https://arxiv.org/abs/2602.05892}
\showURL{\tempurl}


\bibitem[Liu et~al\mbox{.}(2026)]{liu2026process}
\bibfield{author}{\bibinfo{person}{Shuyang Liu}, \bibinfo{person}{Yang Chen},
  \bibinfo{person}{Rahul Krishna}, \bibinfo{person}{Saurabh Sinha},
  \bibinfo{person}{Jatin Ganhotra}, {and} \bibinfo{person}{Reyhaneh
  Jabbarvand}.} \bibinfo{year}{2026}\natexlab{}.
\newblock \showarticletitle{Process-Centric Analysis of Agentic Software
  Systems}.
\newblock \bibinfo{journal}{\emph{Proceedings of the ACM on Programming
  Languages}} \bibinfo{volume}{10}, \bibinfo{number}{OOPSLA1}, Article
  \bibinfo{articleno}{163} (\bibinfo{date}{April} \bibinfo{year}{2026}),
  \bibinfo{numpages}{28}~pages.
\newblock
\href{https://doi.org/10.1145/3798271}{doi:\nolinkurl{10.1145/3798271}}


\bibitem[Liu et~al\mbox{.}(2024)]{liu2023repobench}
\bibfield{author}{\bibinfo{person}{Tianyang Liu}, \bibinfo{person}{Canwen Xu},
  {and} \bibinfo{person}{Julian McAuley}.} \bibinfo{year}{2024}\natexlab{}.
\newblock \showarticletitle{Repobench: Benchmarking repository-level code
  auto-completion systems}. In \bibinfo{booktitle}{\emph{International
  Conference on Learning Representations}}, Vol.~\bibinfo{volume}{2024}.
  \bibinfo{pages}{47832--47850}.
\newblock


\bibitem[Liu et~al\mbox{.}(2018)]{liu2018outdated}
\bibfield{author}{\bibinfo{person}{Zhiyong Liu}, \bibinfo{person}{Huanchao
  Chen}, \bibinfo{person}{Xiangping Chen}, \bibinfo{person}{Xiaonan Luo}, {and}
  \bibinfo{person}{Fan Zhou}.} \bibinfo{year}{2018}\natexlab{}.
\newblock \showarticletitle{Automatic Detection of Outdated Comments During
  Code Changes}. In \bibinfo{booktitle}{\emph{2018 IEEE 42nd Annual Computer
  Software and Applications Conference (COMPSAC)}}, Vol.~\bibinfo{volume}{1}.
  \bibinfo{publisher}{IEEE}, \bibinfo{pages}{154--163}.
\newblock
\href{https://doi.org/10.1109/COMPSAC.2018.00028}{doi:\nolinkurl{10.1109/COMPSAC.2018.00028}}


\bibitem[Liu et~al\mbox{.}(2023)]{liu2023obsolete}
\bibfield{author}{\bibinfo{person}{Zhongxin Liu}, \bibinfo{person}{Xin Xia},
  \bibinfo{person}{David Lo}, \bibinfo{person}{Meng Yan}, {and}
  \bibinfo{person}{Shanping Li}.} \bibinfo{year}{2023}\natexlab{}.
\newblock \showarticletitle{Just-In-Time Obsolete Comment Detection and
  Update}.
\newblock \bibinfo{journal}{\emph{IEEE Transactions on Software Engineering}}
  \bibinfo{volume}{49}, \bibinfo{number}{1} (\bibinfo{year}{2023}),
  \bibinfo{pages}{1--23}.
\newblock
\href{https://doi.org/10.1109/TSE.2021.3138909}{doi:\nolinkurl{10.1109/TSE.2021.3138909}}


\bibitem[Lyu et~al\mbox{.}(2025)]{lyu2025understanding}
\bibfield{author}{\bibinfo{person}{Zongyi Lyu}, \bibinfo{person}{Songqiang
  Chen}, \bibinfo{person}{Zhenlan Ji}, \bibinfo{person}{Liwen Wang},
  \bibinfo{person}{Shuai Wang}, \bibinfo{person}{Daoyuan Wu},
  \bibinfo{person}{Wenxuan Wang}, {and} \bibinfo{person}{Shing-Chi Cheung}.}
  \bibinfo{year}{2025}\natexlab{}.
\newblock \showarticletitle{Understanding and Bridging the Planner-Coder Gap: A
  Systematic Study on the Robustness of Multi-Agent Systems for Code
  Generation}.
\newblock \bibinfo{journal}{\emph{arXiv preprint arXiv:2510.10460}}
  (\bibinfo{year}{2025}).
\newblock


\bibitem[Lyu et~al\mbox{.}(2026)]{lyu2026cam}
\bibfield{author}{\bibinfo{person}{Zongyi Lyu}, \bibinfo{person}{Zhenlan Ji},
  \bibinfo{person}{Songqiang Chen}, \bibinfo{person}{Liwen Wang},
  \bibinfo{person}{Yuheng Huang}, \bibinfo{person}{Shuai Wang}, {and}
  \bibinfo{person}{Shing-Chi Cheung}.} \bibinfo{year}{2026}\natexlab{}.
\newblock \showarticletitle{CAM: A Causality-Based Analysis Framework for
  Multi-agent Code Generation Systems}.
\newblock \bibinfo{journal}{\emph{Proceedings of the ACM on Software
  Engineering}} \bibinfo{volume}{3}, \bibinfo{number}{ISSTA}
  (\bibinfo{year}{2026}).
\newblock
\href{https://doi.org/10.1145/3832238}{doi:\nolinkurl{10.1145/3832238}}


\bibitem[Macke and Doyle(2024)]{macke2024documentation}
\bibfield{author}{\bibinfo{person}{William Macke} {and}
  \bibinfo{person}{Michael Doyle}.} \bibinfo{year}{2024}\natexlab{}.
\newblock \showarticletitle{Testing the Effect of Code Documentation on Large
  Language Model Code Understanding}. In \bibinfo{booktitle}{\emph{Findings of
  the Association for Computational Linguistics: NAACL 2024}}.
  \bibinfo{publisher}{Association for Computational Linguistics},
  \bibinfo{address}{Mexico City, Mexico}, \bibinfo{pages}{1044--1050}.
\newblock
\href{https://doi.org/10.18653/v1/2024.findings-naacl.66}{doi:\nolinkurl{10.18653/v1/2024.findings-naacl.66}}


\bibitem[OpenAI(2025)]{openai_codex}
\bibfield{author}{\bibinfo{person}{OpenAI}.} \bibinfo{year}{2025}\natexlab{}.
\newblock \bibinfo{title}{Codex: {AI} Coding Agent}.
\newblock \bibinfo{howpublished}{\url{https://github.com/openai/codex}}.
\newblock
\newblock
\shownote{Accessed: 2026-08-25}.


\bibitem[{OpenAI}(2026)]{openai2026gpt54mini}
\bibfield{author}{\bibinfo{person}{{OpenAI}}.} \bibinfo{year}{2026}\natexlab{}.
\newblock \bibinfo{title}{Introducing {GPT-5.4 mini} and {nano}}.
\newblock
  \bibinfo{howpublished}{\url{https://openai.com/index/introducing-gpt-5-4-mini-and-nano/}}.
\newblock
\newblock
\shownote{Accessed: 2026-09-19}.


\bibitem[Pan et~al\mbox{.}(2025)]{pan2025swegym}
\bibfield{author}{\bibinfo{person}{Jiayi Pan}, \bibinfo{person}{Xingyao Wang},
  \bibinfo{person}{Graham Neubig}, \bibinfo{person}{Navdeep Jaitly},
  \bibinfo{person}{Heng Ji}, \bibinfo{person}{Alane Suhr}, {and}
  \bibinfo{person}{Yizhe Zhang}.} \bibinfo{year}{2025}\natexlab{}.
\newblock \showarticletitle{Training Software Engineering Agents and Verifiers
  with {SWE}-Gym}. In \bibinfo{booktitle}{\emph{Proceedings of the 42nd
  International Conference on Machine Learning}}
  \emph{(\bibinfo{series}{Proceedings of Machine Learning Research},
  Vol.~\bibinfo{volume}{267})}. \bibinfo{publisher}{PMLR},
  \bibinfo{pages}{47717--47737}.
\newblock
\urldef\tempurl\url{https://proceedings.mlr.press/v267/pan25g.html}
\showURL{\tempurl}


\bibitem[Panthaplackel et~al\mbox{.}(2021)]{panthaplackel2021deep}
\bibfield{author}{\bibinfo{person}{Sheena Panthaplackel},
  \bibinfo{person}{Junyi~Jessy Li}, \bibinfo{person}{Milos Gligoric}, {and}
  \bibinfo{person}{Raymond~J. Mooney}.} \bibinfo{year}{2021}\natexlab{}.
\newblock \showarticletitle{Deep Just-In-Time Inconsistency Detection Between
  Comments and Source Code}.
\newblock \bibinfo{journal}{\emph{Proceedings of the AAAI Conference on
  Artificial Intelligence}} \bibinfo{volume}{35}, \bibinfo{number}{1}
  (\bibinfo{year}{2021}), \bibinfo{pages}{427--435}.
\newblock
\href{https://doi.org/10.1609/aaai.v35i1.16119}{doi:\nolinkurl{10.1609/aaai.v35i1.16119}}


\bibitem[Papadakis et~al\mbox{.}(2019)]{papadakis2019mutation}
\bibfield{author}{\bibinfo{person}{Mike Papadakis}, \bibinfo{person}{Marinos
  Kintis}, \bibinfo{person}{Jie Zhang}, \bibinfo{person}{Yue Jia},
  \bibinfo{person}{Yves~Le Traon}, {and} \bibinfo{person}{Mark Harman}.}
  \bibinfo{year}{2019}\natexlab{}.
\newblock \showarticletitle{Mutation Testing Advances: An Analysis and Survey}.
\newblock In \bibinfo{booktitle}{\emph{Advances in Computers}}.
  Vol.~\bibinfo{volume}{112}. \bibinfo{publisher}{Elsevier},
  \bibinfo{pages}{275--378}.
\newblock
\href{https://doi.org/10.1016/bs.adcom.2018.03.015}{doi:\nolinkurl{10.1016/bs.adcom.2018.03.015}}


\bibitem[{pytest-dev}({[n.\,d.]})]{pytest_repo}
\bibfield{author}{\bibinfo{person}{{pytest-dev}}.}
  \bibinfo{year}{[n.\,d.]}\natexlab{}.
\newblock \bibinfo{title}{{pytest}: The pytest framework}.
\newblock \bibinfo{howpublished}{\url{https://github.com/pytest-dev/pytest}}.
\newblock
\newblock
\shownote{Accessed: 2026-09-29}.


\bibitem[Ratol and Robillard(2017)]{ratol2017fragile}
\bibfield{author}{\bibinfo{person}{Inderjot~Kaur Ratol} {and}
  \bibinfo{person}{Martin~P. Robillard}.} \bibinfo{year}{2017}\natexlab{}.
\newblock \showarticletitle{Detecting Fragile Comments}. In
  \bibinfo{booktitle}{\emph{2017 32nd IEEE/ACM International Conference on
  Automated Software Engineering}}. \bibinfo{publisher}{IEEE},
  \bibinfo{address}{Urbana, IL, USA}, \bibinfo{pages}{112--122}.
\newblock
\href{https://doi.org/10.1109/ASE.2017.8115624}{doi:\nolinkurl{10.1109/ASE.2017.8115624}}


\bibitem[Romazanov et~al\mbox{.}(2026)]{romazanov2026cdbench}
\bibfield{author}{\bibinfo{person}{Artur Romazanov}, \bibinfo{person}{Gordon
  Fraser}, {and} \bibinfo{person}{Steffen Herbold}.}
  \bibinfo{year}{2026}\natexlab{}.
\newblock \showarticletitle{{CDBench}: Benchmarking the Mutation Testing
  Capabilities of {LLM}s with Code Defenders}.
\newblock \bibinfo{journal}{\emph{Empirical Software Engineering}}
  \bibinfo{volume}{31}, \bibinfo{number}{6} (\bibinfo{year}{2026}),
  \bibinfo{pages}{166}.
\newblock
\href{https://doi.org/10.1007/s10664-026-10901-8}{doi:\nolinkurl{10.1007/s10664-026-10901-8}}


\bibitem[Rong et~al\mbox{.}(2025)]{rong2025comment}
\bibfield{author}{\bibinfo{person}{Guoping Rong}, \bibinfo{person}{Yongda Yu},
  \bibinfo{person}{Song Liu}, \bibinfo{person}{Xin Tan},
  \bibinfo{person}{Tianyi Zhang}, \bibinfo{person}{Haifeng Shen}, {and}
  \bibinfo{person}{Jidong Hu}.} \bibinfo{year}{2025}\natexlab{}.
\newblock \showarticletitle{Code Comment Inconsistency Detection and
  Rectification Using a Large Language Model}. In
  \bibinfo{booktitle}{\emph{2025 IEEE/ACM 47th International Conference on
  Software Engineering}}. \bibinfo{publisher}{IEEE}, \bibinfo{address}{Ottawa,
  ON, Canada}, \bibinfo{pages}{1832--1843}.
\newblock
\href{https://doi.org/10.1109/ICSE55347.2025.00035}{doi:\nolinkurl{10.1109/ICSE55347.2025.00035}}


\bibitem[Shi et~al\mbox{.}(2011)]{shi2011api}
\bibfield{author}{\bibinfo{person}{Lin Shi}, \bibinfo{person}{Hao Zhong},
  \bibinfo{person}{Tao Xie}, {and} \bibinfo{person}{Mingshu Li}.}
  \bibinfo{year}{2011}\natexlab{}.
\newblock \showarticletitle{An Empirical Study on Evolution of {API}
  Documentation}. In \bibinfo{booktitle}{\emph{Fundamental Approaches to
  Software Engineering}} \emph{(\bibinfo{series}{Lecture Notes in Computer
  Science}, Vol.~\bibinfo{volume}{6603})}. \bibinfo{publisher}{Springer},
  \bibinfo{pages}{416--431}.
\newblock
\href{https://doi.org/10.1007/978-3-642-19811-3_29}{doi:\nolinkurl{10.1007/978-3-642-19811-3_29}}


\bibitem[Steidl et~al\mbox{.}(2013)]{steidl2013quality}
\bibfield{author}{\bibinfo{person}{Daniela Steidl}, \bibinfo{person}{Benjamin
  Hummel}, {and} \bibinfo{person}{Elmar J{\"u}rgens}.}
  \bibinfo{year}{2013}\natexlab{}.
\newblock \showarticletitle{Quality Analysis of Source Code Comments}. In
  \bibinfo{booktitle}{\emph{2013 IEEE 21st International Conference on Program
  Comprehension (ICPC)}}. \bibinfo{publisher}{IEEE}, \bibinfo{pages}{83--92}.
\newblock
\href{https://doi.org/10.1109/ICPC.2013.6613836}{doi:\nolinkurl{10.1109/ICPC.2013.6613836}}


\bibitem[{SWE-agent Team}(2026)]{sweagent2026defaultconfig}
\bibfield{author}{\bibinfo{person}{{SWE-agent Team}}.}
  \bibinfo{year}{2026}\natexlab{}.
\newblock \bibinfo{title}{{SWE-agent} Default Agent Configuration}.
\newblock
  \bibinfo{howpublished}{\url{https://github.com/SWE-agent/SWE-agent/blob/main/config/default.yaml}}.
\newblock
\newblock
\shownote{Accessed: 2026-09-19}.


\bibitem[Tan et~al\mbox{.}(2007)]{tan2007icomment}
\bibfield{author}{\bibinfo{person}{Lin Tan}, \bibinfo{person}{Ding Yuan},
  \bibinfo{person}{Gopal Krishna}, {and} \bibinfo{person}{Yuanyuan Zhou}.}
  \bibinfo{year}{2007}\natexlab{}.
\newblock \showarticletitle{{iComment}: Bugs or Bad Comments?}. In
  \bibinfo{booktitle}{\emph{Proceedings of the Twenty-First ACM Symposium on
  Operating Systems Principles}}. \bibinfo{publisher}{ACM},
  \bibinfo{address}{Stevenson, WA, USA}, \bibinfo{pages}{145--158}.
\newblock
\href{https://doi.org/10.1145/1294261.1294276}{doi:\nolinkurl{10.1145/1294261.1294276}}


\bibitem[Tan et~al\mbox{.}(2012)]{tan2012tcomment}
\bibfield{author}{\bibinfo{person}{Shin~Hwei Tan}, \bibinfo{person}{Darko
  Marinov}, \bibinfo{person}{Lin Tan}, {and} \bibinfo{person}{Gary~T.
  Leavens}.} \bibinfo{year}{2012}\natexlab{}.
\newblock \showarticletitle{{@tComment}: Testing {Javadoc} Comments to Detect
  Comment-Code Inconsistencies}. In \bibinfo{booktitle}{\emph{2012 IEEE Fifth
  International Conference on Software Testing, Verification and Validation}}.
  \bibinfo{publisher}{IEEE}, \bibinfo{address}{Montreal, QC, Canada},
  \bibinfo{pages}{260--269}.
\newblock
\href{https://doi.org/10.1109/ICST.2012.106}{doi:\nolinkurl{10.1109/ICST.2012.106}}


\bibitem[Ulfat et~al\mbox{.}(2026)]{ulfat2026trust}
\bibfield{author}{\bibinfo{person}{Noshin Ulfat},
  \bibinfo{person}{Ahsanul~Ameen Sabit}, {and} \bibinfo{person}{Soneya~Binta
  Hossain}.} \bibinfo{year}{2026}\natexlab{}.
\newblock \bibinfo{title}{Measuring {LLM} Trust Allocation Across Conflicting
  Software Artifacts}.
\newblock
\showeprint[arxiv]{2604.03447}~[cs.SE]
\urldef\tempurl\url{https://arxiv.org/abs/2604.03447}
\showURL{\tempurl}


\bibitem[Wang et~al\mbox{.}(2026a)]{wang2026boosting}
\bibfield{author}{\bibinfo{person}{Bo Wang}, \bibinfo{person}{Ming Deng},
  \bibinfo{person}{Mingda Chen}, \bibinfo{person}{Chengran Yang},
  \bibinfo{person}{Youfang Lin}, \bibinfo{person}{Mark Harman},
  \bibinfo{person}{Mike Papadakis}, {and} \bibinfo{person}{Jie~M. Zhang}.}
  \bibinfo{year}{2026}\natexlab{a}.
\newblock \showarticletitle{Boosting {LLM}s for Mutation Generation}.
\newblock \bibinfo{journal}{\emph{Proceedings of the ACM on Software
  Engineering}} \bibinfo{volume}{3}, \bibinfo{number}{FSE}, Article
  \bibinfo{articleno}{FSE149} (\bibinfo{date}{July} \bibinfo{year}{2026}),
  \bibinfo{numpages}{24}~pages.
\newblock
\href{https://doi.org/10.1145/3808156}{doi:\nolinkurl{10.1145/3808156}}


\bibitem[Wang et~al\mbox{.}(2026b)]{wang2026repositorymemory}
\bibfield{author}{\bibinfo{person}{Boshi Wang}, \bibinfo{person}{Weijian Xu},
  \bibinfo{person}{Yunsheng Li}, \bibinfo{person}{Xuemei Gao},
  \bibinfo{person}{Yujia Xie}, \bibinfo{person}{Huan Sun}, {and}
  \bibinfo{person}{Dongdong Chen}.} \bibinfo{year}{2026}\natexlab{b}.
\newblock \showarticletitle{Improving Code Localization with Repository
  Memory}. In \bibinfo{booktitle}{\emph{The Fourteenth International Conference
  on Learning Representations}}.
\newblock
\urldef\tempurl\url{https://proceedings.iclr.cc/paper_files/paper/2026/hash/b4c06f095368497f3ac19422efef8133-Abstract-Conference.html}
\showURL{\tempurl}


\bibitem[Wang et~al\mbox{.}(2025)]{wang2024openhands}
\bibfield{author}{\bibinfo{person}{Xingyao Wang}, \bibinfo{person}{Boxuan Li},
  \bibinfo{person}{Yufan Song}, \bibinfo{person}{Frank~F Xu},
  \bibinfo{person}{Xiangru Tang}, \bibinfo{person}{Mingchen Zhuge},
  \bibinfo{person}{Jiayi Pan}, \bibinfo{person}{Yueqi Song},
  \bibinfo{person}{Bowen Li}, \bibinfo{person}{Jaskirat Singh},
  {et~al\mbox{.}}} \bibinfo{year}{2025}\natexlab{}.
\newblock \showarticletitle{Openhands: An open platform for ai software
  developers as generalist agents}. In \bibinfo{booktitle}{\emph{International
  Conference on Learning Representations}}, Vol.~\bibinfo{volume}{2025}.
  \bibinfo{pages}{65882--65919}.
\newblock


\bibitem[Wen et~al\mbox{.}(2019)]{wen2019inconsistencies}
\bibfield{author}{\bibinfo{person}{Fengcai Wen}, \bibinfo{person}{Csaba Nagy},
  \bibinfo{person}{Gabriele Bavota}, {and} \bibinfo{person}{Michele Lanza}.}
  \bibinfo{year}{2019}\natexlab{}.
\newblock \showarticletitle{A Large-Scale Empirical Study on Code-Comment
  Inconsistencies}. In \bibinfo{booktitle}{\emph{2019 IEEE/ACM 27th
  International Conference on Program Comprehension}}.
  \bibinfo{publisher}{IEEE}, \bibinfo{address}{Montreal, QC, Canada},
  \bibinfo{pages}{53--64}.
\newblock
\href{https://doi.org/10.1109/ICPC.2019.00019}{doi:\nolinkurl{10.1109/ICPC.2019.00019}}


\bibitem[Xia et~al\mbox{.}(2025)]{xia2024agentless}
\bibfield{author}{\bibinfo{person}{Chunqiu~Steven Xia}, \bibinfo{person}{Yinlin
  Deng}, \bibinfo{person}{Soren Dunn}, {and} \bibinfo{person}{Lingming Zhang}.}
  \bibinfo{year}{2025}\natexlab{}.
\newblock \showarticletitle{Demystifying {LLM}-Based Software Engineering
  Agents}.
\newblock \bibinfo{journal}{\emph{Proceedings of the ACM on Software
  Engineering}} \bibinfo{volume}{2}, \bibinfo{number}{FSE}, Article
  \bibinfo{articleno}{FSE037} (\bibinfo{date}{July} \bibinfo{year}{2025}),
  \bibinfo{numpages}{24}~pages.
\newblock
\href{https://doi.org/10.1145/3715754}{doi:\nolinkurl{10.1145/3715754}}


\bibitem[Xu et~al\mbox{.}(2023)]{xu2023dataquality}
\bibfield{author}{\bibinfo{person}{Shengbin Xu}, \bibinfo{person}{Yuan Yao},
  \bibinfo{person}{Feng Xu}, \bibinfo{person}{Tianxiao Gu},
  \bibinfo{person}{Jingwei Xu}, {and} \bibinfo{person}{Xiaoxing Ma}.}
  \bibinfo{year}{2023}\natexlab{}.
\newblock \showarticletitle{Data Quality Matters: A Case Study of Obsolete
  Comment Detection}. In \bibinfo{booktitle}{\emph{2023 IEEE/ACM 45th
  International Conference on Software Engineering (ICSE)}}.
  \bibinfo{publisher}{IEEE}, \bibinfo{pages}{781--793}.
\newblock
\href{https://doi.org/10.1109/ICSE48619.2023.00074}{doi:\nolinkurl{10.1109/ICSE48619.2023.00074}}


\bibitem[Xu et~al\mbox{.}(2026)]{xu2026docprism}
\bibfield{author}{\bibinfo{person}{Xiaomeng Xu}, \bibinfo{person}{Zahin Wahab},
  \bibinfo{person}{Reid Holmes}, {and} \bibinfo{person}{Caroline Lemieux}.}
  \bibinfo{year}{2026}\natexlab{}.
\newblock \showarticletitle{{DocPrism}: Multi-lingual Detection of
  Incorrectness Inconsistencies between Code and Documentation}.
\newblock \bibinfo{journal}{\emph{Proceedings of the ACM on Software
  Engineering}} \bibinfo{volume}{3}, \bibinfo{number}{ISSTA}
  (\bibinfo{year}{2026}), \bibinfo{numpages}{22}~pages.
\newblock
\href{https://doi.org/10.1145/3832248}{doi:\nolinkurl{10.1145/3832248}}


\bibitem[Xu et~al\mbox{.}(2024)]{xu2024confidence}
\bibfield{author}{\bibinfo{person}{Zhengkang Xu}, \bibinfo{person}{Shikai Guo},
  \bibinfo{person}{Yumiao Wang}, \bibinfo{person}{Rong Chen},
  \bibinfo{person}{Hui Li}, \bibinfo{person}{Xiaochen Li}, {and}
  \bibinfo{person}{He Jiang}.} \bibinfo{year}{2024}\natexlab{}.
\newblock \showarticletitle{Code Comment Inconsistency Detection Based on
  Confidence Learning}.
\newblock \bibinfo{journal}{\emph{IEEE Transactions on Software Engineering}}
  \bibinfo{volume}{50}, \bibinfo{number}{3} (\bibinfo{year}{2024}),
  \bibinfo{pages}{598--617}.
\newblock
\href{https://doi.org/10.1109/TSE.2024.3358489}{doi:\nolinkurl{10.1109/TSE.2024.3358489}}


\bibitem[Yang et~al\mbox{.}(2024)]{yang2024sweagent}
\bibfield{author}{\bibinfo{person}{John Yang}, \bibinfo{person}{Carlos~E.
  Jimenez}, \bibinfo{person}{Alexander Wettig}, \bibinfo{person}{Kilian
  Lieret}, \bibinfo{person}{Shunyu Yao}, \bibinfo{person}{Karthik Narasimhan},
  {and} \bibinfo{person}{Ofir Press}.} \bibinfo{year}{2024}\natexlab{}.
\newblock \showarticletitle{{SWE-agent}: Agent-Computer Interfaces Enable
  Automated Software Engineering}. In \bibinfo{booktitle}{\emph{Advances in
  Neural Information Processing Systems}}, Vol.~\bibinfo{volume}{37}.
  \bibinfo{publisher}{Curran Associates, Inc.}, \bibinfo{address}{Vancouver,
  Canada}, \bibinfo{pages}{50528--50652}.
\newblock
\href{https://doi.org/10.52202/079017-1601}{doi:\nolinkurl{10.52202/079017-1601}}


\bibitem[Zan et~al\mbox{.}(2025)]{zan2025multiswebench}
\bibfield{author}{\bibinfo{person}{Daoguang Zan}, \bibinfo{person}{Zhirong
  Huang}, \bibinfo{person}{Wei Liu}, \bibinfo{person}{Hanwu Chen},
  \bibinfo{person}{Shulin Xin}, \bibinfo{person}{Linhao Zhang},
  \bibinfo{person}{Qi Liu}, \bibinfo{person}{Li Aoyan}, \bibinfo{person}{Lu
  Chen}, \bibinfo{person}{Xiaojian Zhong}, \bibinfo{person}{Siyao Liu},
  \bibinfo{person}{Yongsheng Xiao}, \bibinfo{person}{Liangqiang Chen},
  \bibinfo{person}{Yuyu Zhang}, \bibinfo{person}{Jing Su},
  \bibinfo{person}{Tianyu Liu}, \bibinfo{person}{RUI LONG},
  \bibinfo{person}{Ming Ding}, {and} \bibinfo{person}{liang xiang}.}
  \bibinfo{year}{2025}\natexlab{}.
\newblock \showarticletitle{Multi-SWE-bench: A Multilingual Benchmark for Issue
  Resolving}. In \bibinfo{booktitle}{\emph{Advances in Neural Information
  Processing Systems}}, Vol.~\bibinfo{volume}{38, Main Conference}.
\newblock
\href{https://doi.org/10.52202/085713-2111}{doi:\nolinkurl{10.52202/085713-2111}}


\bibitem[Zhang et~al\mbox{.}(2023)]{zhang2023repocoder}
\bibfield{author}{\bibinfo{person}{Fengji Zhang}, \bibinfo{person}{Bei Chen},
  \bibinfo{person}{Yue Zhang}, \bibinfo{person}{Jacky Keung},
  \bibinfo{person}{Jin Liu}, \bibinfo{person}{Daoguang Zan},
  \bibinfo{person}{Yi Mao}, \bibinfo{person}{Jian-Guang Lou}, {and}
  \bibinfo{person}{Weizhu Chen}.} \bibinfo{year}{2023}\natexlab{}.
\newblock \showarticletitle{{RepoCoder}: Repository-Level Code Completion
  Through Iterative Retrieval and Generation}. In
  \bibinfo{booktitle}{\emph{Proceedings of the 2023 Conference on Empirical
  Methods in Natural Language Processing}}. \bibinfo{publisher}{Association for
  Computational Linguistics}, \bibinfo{address}{Singapore},
  \bibinfo{pages}{2471--2484}.
\newblock
\href{https://doi.org/10.18653/v1/2023.emnlp-main.151}{doi:\nolinkurl{10.18653/v1/2023.emnlp-main.151}}


\bibitem[Zhang et~al\mbox{.}(2024a)]{zhang2024codeagent}
\bibfield{author}{\bibinfo{person}{Kechi Zhang}, \bibinfo{person}{Jia Li},
  \bibinfo{person}{Ge Li}, \bibinfo{person}{Xianjie Shi}, {and}
  \bibinfo{person}{Zhi Jin}.} \bibinfo{year}{2024}\natexlab{a}.
\newblock \showarticletitle{{CodeAgent}: Enhancing Code Generation with
  Tool-Integrated Agent Systems for Real-World Repo-level Coding Challenges}.
  In \bibinfo{booktitle}{\emph{Proceedings of the 62nd Annual Meeting of the
  Association for Computational Linguistics (Volume 1: Long Papers)}}.
  \bibinfo{publisher}{Association for Computational Linguistics},
  \bibinfo{address}{Bangkok, Thailand}, \bibinfo{pages}{13643--13658}.
\newblock
\href{https://doi.org/10.18653/v1/2024.acl-long.737}{doi:\nolinkurl{10.18653/v1/2024.acl-long.737}}


\bibitem[Zhang et~al\mbox{.}(2025)]{zhang2025swebenchlive}
\bibfield{author}{\bibinfo{person}{Linghao Zhang}, \bibinfo{person}{Shilin He},
  \bibinfo{person}{Chaoyun Zhang}, \bibinfo{person}{Yu Kang},
  \bibinfo{person}{Bowen Li}, \bibinfo{person}{Chengxing Xie},
  \bibinfo{person}{Junhao Wang}, \bibinfo{person}{Maoquan Wang},
  \bibinfo{person}{Yufan Huang}, \bibinfo{person}{Shengyu Fu},
  \bibinfo{person}{Elsie Nallipogu}, \bibinfo{person}{Qingwei Lin},
  \bibinfo{person}{Yingnong Dang}, \bibinfo{person}{Saravan Rajmohan}, {and}
  \bibinfo{person}{Dongmei Zhang}.} \bibinfo{year}{2025}\natexlab{}.
\newblock \showarticletitle{{SWE-bench} Goes Live!}. In
  \bibinfo{booktitle}{\emph{Advances in Neural Information Processing
  Systems}}, Vol.~\bibinfo{volume}{38}. \bibinfo{publisher}{Curran Associates,
  Inc.}, \bibinfo{address}{San Diego, CA, USA and Mexico City, Mexico},
  \bibinfo{pages}{163347--163372}.
\newblock
\href{https://doi.org/10.52202/085713-4923}{doi:\nolinkurl{10.52202/085713-4923}}


\bibitem[Zhang et~al\mbox{.}(2024b)]{zhang2024autocoderover}
\bibfield{author}{\bibinfo{person}{Yuntong Zhang}, \bibinfo{person}{Haifeng
  Ruan}, \bibinfo{person}{Zhiyu Fan}, {and} \bibinfo{person}{Abhik
  Roychoudhury}.} \bibinfo{year}{2024}\natexlab{b}.
\newblock \showarticletitle{{AutoCodeRover}: Autonomous Program Improvement}.
  In \bibinfo{booktitle}{\emph{Proceedings of the 33rd ACM SIGSOFT
  International Symposium on Software Testing and Analysis}}.
  \bibinfo{publisher}{ACM}, \bibinfo{address}{Vienna, Austria},
  \bibinfo{pages}{1592--1604}.
\newblock
\href{https://doi.org/10.1145/3650212.3680384}{doi:\nolinkurl{10.1145/3650212.3680384}}


\bibitem[Zhao et~al\mbox{.}(2026)]{zhao2026failureprocess}
\bibfield{author}{\bibinfo{person}{Xiangxin Zhao}, \bibinfo{person}{Han Li},
  \bibinfo{person}{Shuaiting Li}, \bibinfo{person}{Tianyi Zhao},
  \bibinfo{person}{Earl~T. Barr}, \bibinfo{person}{Federica Sarro}, {and}
  \bibinfo{person}{He Ye}.} \bibinfo{year}{2026}\natexlab{}.
\newblock \bibinfo{title}{Failure as a Process: An Anatomy of {CLI} Coding
  Agent Trajectories}.
\newblock
\showeprint[arxiv]{2607.09510}~[cs.SE]
\urldef\tempurl\url{https://arxiv.org/abs/2607.09510}
\showURL{\tempurl}


\end{thebibliography}

\end{document}